\documentclass[sigplan,screen]{acmart}

\usepackage{minted}
\newminted[shellcmd]{bash}{frame=single, framesep=4pt, rulecolor=\color{black}, style=bw, fontsize=\footnotesize, breaklines, breakafter=/, breakindent=1.5em}
\usepackage{subcaption}
\usepackage{algorithm}
\usepackage{algpseudocode}
\usepackage{xspace}
\usepackage{enumitem}
\usepackage{hyperref}
\usepackage{tabularx}
\usepackage{float}
\usepackage{tikz}
\usepackage{mdframed}
\newcommand*\circled[1]{\tikz[baseline=(char.base)]{\node[shape=circle,draw,inner sep=2pt] (char) {#1};}}

\renewcommand\footnotetextcopyrightpermission[1]{} 
\newcommand{\sys}{SALTyRN\xspace}
\setlist[itemize]{leftmargin=*, topsep=0.5em}
\setlist[enumerate]{leftmargin=*, topsep=0.5em}

\newif\ifshowcomment

\showcommenttrue

\begin{document}

\title{\sys: An End-to-End Tool for Verified and Optimized Neon-to-RVV Kernel Translation}

\author{Keagan Chern}
\affiliation{%
  \institution{University of California, Berkeley}
  \city{Berkeley}
  \state{CA}
  \country{USA}
}
\email{kchern2@berkeley.edu}

\author{Charles Hong}
\affiliation{%
  \institution{University of California, Berkeley}
  \city{Berkeley}
  \state{CA}
  \country{USA}
}
\email{charleshong@berkeley.edu}

\author{Yakun Sophia Shao}
\affiliation{%
  \institution{University of California, Berkeley}
  \city{Berkeley}
  \state{CA}
  \country{USA}
}
\email{ysshao@berkeley.edu}

\author{Alvin Cheung}
\affiliation{%
  \institution{University of California, Berkeley}
  \city{Berkeley}
  \state{CA}
  \country{USA}
}
\email{akcheung@berkeley.edu}

\renewcommand{\shortauthors}{Chern et al.}

\begin{abstract}
Modern CPUs rely on SIMD extensions to
accelerate data-parallel workloads, but optimized intrinsic code remains difficult to port across vector ISAs. Arm Neon exposes fixed-size vector operations, whereas RISC-V Vector (RVV) uses a vector-length-agnostic execution model, so migration requires changes to loop structure, tail handling, and intrinsic selection. Manual rewriting is slow and error-prone, while existing portable approaches do not provide automated Neon-to-RVV translation with formal correctness checking.

In this tool paper, we present \sys, an end-to-end tool for AI-assisted Neon-to-RVV translation. \sys first uses structured prompts with architectural constraints and intrinsics semantics to generate compilable RVV candidates, using compiler feedback for iterative repair. It then checks bounded semantic equivalence using SMT-based symbolic execution over modeled Neon and RVV intrinsic semantics. Finally, the verified RVV baselines are optimized against the Saturn RVV backend using compilation, correctness, and performance feedback, with the final optimized candidate symbolically re-verified before acceptance.

We evaluate \sys on 35 XNNPack kernels with both Neon implementations and handwritten RVV baselines. The generated RVV kernels pass bounded equivalence checks across representative batch sizes.
At \texttt{VLEN}=512, optimized RVV kernels achieve per-kernel geometric-mean speedups over the evaluated workload sizes of up to $3.3\times$ over handwritten RVV and up to $28.3\times$ over state-of-the-art baselines, demonstrating a practical path toward correctness-aware and performance-conscious SIMD kernel migration.
\end{abstract}

\maketitle
\pagestyle{plain}
\thispagestyle{plain}

\section{Introduction}
Hardware specialization has become a central driver of
performance and energy efficiency in modern computer
systems~\cite{b2,b3,b4}. Accelerators such as GPUs, TPUs,
and domain-specific processing units have delivered
substantial performance gains for tensor processing, parallel data
processing, and networking workloads \cite{b1,b6}. However,
this specialization also fragments the programming landscape:
specialized hardware is often exposed through architecture-specific programming interfaces, runtime systems, or
domain-specific languages (DSLs) \cite{habana_docs,b7}.
As a result, developers must frequently rewrite existing
implementations for new architectures and optimization
constraints, and such code migration is both time-consuming and
error-prone.

SIMD vector units exemplify this problem.
ARM Neon~\cite{b11} and the RISC-V Vector extension
(RVV)~\cite{riscv_v_spec} both target data-parallel kernels through
low-level intrinsics, yet they embody fundamentally
different execution models: Neon exposes a fixed-width
128-bit SIMD interface, while RVV adopts a
vector-length-agnostic model where the hardware
vector length is queried at runtime. Neon has a mature ecosystem of hand-optimized SIMD kernels, making these implementations a valuable source for porting to RVV rather than rewriting performance-critical kernels from scratch. Although a straightforward translation can preserve Neon's 128-bit execution granularity with relatively little restructuring, doing so would provide only functional portability and underutilize wider RVV vector length, limiting the performance offered by RVV's vector-length-agnostic model.

Translating an optimized Neon kernel to RVV therefore requires
restructuring loops, changing how leftover elements at the end of a vectorized loop are handled, and data movement
to preserve semantics under a different architectural
contract. This translation has two coupled challenges:
\emph{semantic correctness}: the generated RVV code must
produce equivalent outputs across all modeled input
configurations, and discovering \emph{target-aware performance optimization}: a
na\"{\i}ve structure-preserving translation may leave
significant performance on the table by failing to exploit
RVV features and scheduling opportunities, for instance determining how many vector registers are grouped for each vector operand (LMUL), software-pipelining, widening arithmetic, and loop unrolling that interleaves scalar and vector issue.

Existing approaches address these challenges only in part.
Compiler auto-vectorization cannot translate hand-tuned
intrinsic kernels~\cite{10974828}; portability libraries
such as SIMDe~\cite{b13} rely on hand-engineered mappings
without formal correctness guarantees; and LLM-based
systems such as LLMLift~\cite{b16} and
Autocomp~\cite{autocomp} target either correctness-aware
lifting or hardware-aware optimization, but not both in
an end-to-end SIMD translation pipeline.

We present \textbf{\sys}\footnote{Stands for Semantically Aligned LLM-driven Translation for RVV and Neon}, a tool for translating ARM Neon intrinsic kernels into {\em both} semantically verified and performance-optimized RVV intrinsic kernels. \sys uses an LLM guided by structured architectural prompts to generate candidate RVV implementations, verifies them via SMT-based symbolic execution, and then applies hardware-aware optimizations with re-verification. The key enabler is a source-level symbolic execution framework that runs the original C kernels against symbolic models of Neon and RVV intrinsics. For each bounded configuration, ordinary C control flow and pointer arithmetic execute normally, while vector and memory operations construct symbolic expressions over all possible input values. This allows structurally different Neon and RVV implementations to be compared semantically, and the verified RVV result then serves as a stable reference for subsequent hardware-aware optimization. In sum, we make the following contributions in this tool paper:
\begin{itemize}
\item To the best of our knowledge, \sys is the first end-to-end, correctness-first pipeline that combines LLM-guided Neon-to-RVV intrinsic translation, SMT-based bounded semantic equivalence checking, and hardware-targeted optimization in a single integrated workflow.

\item \sys comes with the first symbolic intrinsic library that models both Neon and RVV vector semantics using SMT terms, enabling automated equivalence checking without manual proof effort.

\item We evaluated \sys using 35 XNNPACK microkernels. The results show that \sys-generated RVV kernels outperform GCC auto-vectorized baselines by $5.2\times$ geomean speedup, and achieve a $1.33\times$ geomean speedup over expert-written RVV after optimization at \texttt{VLEN}=512.
\end{itemize}
\noindent The tool, benchmark suite, and symbolic intrinsic
library are publicly available.\footnote{https://github.com/keaganchern/SALTyRN-AE}

\section{Background}

\subsection{SIMD with RVV and Neon}
Fig.~\ref{fig:scalar-vmulc} illustrates a scalar implementation
of FP32 vector--scalar multiplication, which processes one
element per loop iteration. In contrast, SIMD enables a
single instruction to operate on multiple data elements
simultaneously. ARM Neon \cite{b11} is a widely deployed SIMD extension that provides a fixed set of 128-bit vector registers, which can be interpreted as vectors of 8-, 16-, 32-, or 64-bit elements in both integer and floating point formats. Due to its fixed-width execution model, Neon requires explicit handling of data that does not align with vector boundaries, typically using a vectorized loop followed by an epilogue for the remaining elements. Fig.~\ref{fig:Neon-vmulc} illustrates this pattern:
lines 6--10 form the main vectorized loop, processing four
FP32 elements per iteration, while lines 11--22 implement
the tail epilogue. The tail loads and multiplies four
elements (lines 12--13), even when fewer than four elements
remain, and conditionally stores only the valid results
(lines 15--21).

\begin{figure}[t]
\centering

\begin{subfigure}{\linewidth}
\begin{minted}[
  fontsize=\scriptsize,
  baselinestretch=0.85,
  linenos,
  numbersep=3pt,
  xleftmargin=1.2em,
  breaklines,
  breakautoindent=false
]{c}
void xnn_f32_vmulc_ukernel__Neon_u4(
    size_t batch, const float* input_a,
    const float* input_b, float* output, ...)
{
  const float32x4_t vb = vld1q_dup_f32(input_b);
  for (; batch >= 4 * sizeof(float); batch -= 4 * sizeof(float)) {
    const float32x4_t va = vld1q_f32(input_a); input_a += 4;
    float32x4_t vacc = vmulq_f32(va, vb);
    vst1q_f32(output, vacc); output += 4;
  }
  if (batch != 0) {
    const float32x4_t va = vld1q_f32(input_a);
    float32x4_t vacc = vmulq_f32(va, vb);
    float32x2_t vacc_lo = vget_low_f32(vacc);
    if (batch & (2 * sizeof(float))) {
      vst1_f32(output, vacc_lo); output += 2;
      vacc_lo = vget_high_f32(vacc);
    }
    if (batch & (1 * sizeof(float))) {
      vst1_lane_f32(output, vacc_lo, 0);
    }
  }
}
\end{minted}
\caption{Neon source kernel.}
\label{fig:Neon-vmulc}
\end{subfigure}

\medskip

\begin{subfigure}{\linewidth}
\begin{minted}[
  fontsize=\scriptsize,
  baselinestretch=0.85,
  linenos,
  numbersep=3pt,
  xleftmargin=1.2em,
  breaklines,
  breakautoindent=false
]{c}
void xnn_f32_vmulc_ukernel__rvv_u4(
    size_t batch, const float* input_a,
    const float* input_b, float* output, ...)
{
  size_t n = batch / sizeof(*input_a);
  const float vb = *input_b;
  while (n != 0) {
    const size_t vl = __riscv_vsetvl_e32m2(n);
    const vfloat32m2_t va =
        __riscv_vle32_v_f32m2(input_a, vl);
    const vfloat32m2_t vacc =
        __riscv_vfmul_vf_f32m2(va, vb, vl);
    __riscv_vse32_v_f32m2(output, vacc, vl);
    input_a += vl;
    output += vl;
    n -= vl;
  }
}
\end{minted}
\caption{Generated and verified RVV translation.}
\label{fig:rvv-vmulc}
\end{subfigure}

\medskip

\begin{subfigure}{\linewidth}
\begin{minted}[
  fontsize=\scriptsize,
  baselinestretch=0.85,
  linenos,
  numbersep=3pt,
  xleftmargin=1.2em,
  breaklines,
  breakautoindent=false
]{c}
void xnn_f32_vmulc_ukernel__scalar_u1(
    size_t batch, const float* input_a,
    const float* input_b, float* output, ...)
{
  size_t n = batch / sizeof(*input_a);
  const float vb = *input_b;
  while (n != 0) {
    const size_t vl = 1;
    const float va = *input_a;
    const float acc = va * vb;
    *output = acc;
    input_a += vl;
    output += vl;
    n -= vl;
  }
}
\end{minted}
\caption{scalar implementation.}
\label{fig:scalar-vmulc}
\end{subfigure}

\caption{FP32 vector multiply by a scalar constant:
(a) the fixed-width Neon source,
(b) its vector-length-agnostic RVV translation, and
(c) the corresponding scalar implementation.}
\label{fig:vmulc}
\end{figure}

In contrast, RVV~\cite{riscv_v_spec} adopts a vector-length-agnostic (VLA) programming model, allowing the active vector length (\texttt{vl}) to be determined at runtime. The maximum number of elements that can be processed in a vector operation depends on the hardware vector register width (VLEN, measured in bits), the element width (SEW), and the register grouping factor (LMUL). LMUL enables multiple vector registers to be grouped into a single logical vector. For example, when LMUL = 2, pairs of physical registers are combined to form a single logical register, effectively doubling the vector length at the cost of reducing the number of available registers. Fig.~\ref{fig:rvv-vmulc} uses this configuration: line 8 sets the active vector length for 32-bit elements with LMUL = 2, while the \texttt{vfloat32m2\_t} types on lines 9 and 11 encode the same element width and register grouping. Unlike the Neon source, line 12 implicitly broadcasts the scalar multiplier \texttt{vb} across the active lanes. The dynamic vector length also eliminates the need for a separate tail epilogue and input overreads.

Importantly, translating Neon to RVV is not a syntactic remapping problem. A fixed-\texttt{vl} translation could preserve Neon's 128-bit structure and semantics, but would effectively emulate Neon on RVV and leave performance available from wider vector configurations unused. Because the two execution models disagree on how vector length is determined and how trailing elements are handled, a correct and performant translation must preserve the observable input--output semantics of the source kernel rather than mirror its instruction structure. Correctness therefore cannot be inferred from a one-to-one intrinsic correspondence, and must instead be checked at the level of observable behavior.

\subsection{Bounded Symbolic Equivalence Checking}

Symbolic equivalence checking is a verification technique for proving that two programs produce the same observable outputs over a specified input domain. Instead of executing a program on concrete test inputs, symbolic execution replaces input values with symbolic variables~\cite{Alive2}. Program operations then construct symbolic expressions over those variables, representing the behavior of the program for all possible values in the modeled domain. For SIMD kernels, this requires modeling vector loads, arithmetic operations, lane-level operations, and stores as symbolic transformations over bitvectors or floating-point terms.

To check equivalence between two implementations, a verification harness executes both programs on the same symbolic inputs and compares their outputs. The check is encoded as a counterexample search: an SMT solver is asked whether there exists an assignment to the symbolic inputs that causes any compared output element to differ. If the formula is satisfiable, the solver returns a concrete witness showing an input on which the two implementations disagree. If the formula is unsatisfiable, then no such counterexample exists within the modeled domain.

In \sys, equivalence checking is bounded by input size and target hardware configuration. The verifier checks a finite set of input sizes for the intended hardware targets, with \texttt{VLEN} fixed to the vector-register width of each target processor. The runtime active length \texttt{vl} may still vary during execution; symbolic execution captures these changes through the modeled \texttt{vsetvl} semantics and applies subsequent vector operations to the corresponding active lanes. For each selected configuration, input values remain symbolic, so a successful check establishes equivalence for all modeled input values rather than only those sampled by concrete tests.

Bounded verification is motivated by the structure of SIMD microkernels: larger inputs often repeat the same vector computation, while increasing the input bound exercises additional iterations and partial-vector cases. The verifier therefore starts with smaller configurations and grows the input size until a counterexample is found or the verification budget is exhausted. Each completed configuration establishes equivalence for all modeled input values at that size, while larger bounds provide additional coverage of lane ordering and selection, pointer updates, and remainder handling.

\subsection{LLM-Assisted Translation and Optimization}

LLM-assisted transpilers can generate candidate translations, but the generated code is often unverified. LLMLift~\cite{b16}, for example, separates generation from verification: the LLM proposes a translation, and a verifier checks equivalence.

This separation is especially useful for SIMD intrinsic translation, where correctness depends on low-level ISA semantics such as load/store behavior, lane permutations, vector-length handling, and tail processing. However, semantic equivalence alone does not ensure efficient use of the target hardware: an equivalent RVV kernel may still underutilize features such as decoupled access/execute paths, vector chaining, independent load/store/execute sequencers, and limited out-of-order slip between pipelines. Exploiting these features requires finding implementation choices that improve performance. Although an LLM can attempt translation and optimization together, \sys separates these stages to establish a verified RVV implementation before exploring performance-driven transformations. Phase~1 checks semantic preservation across Neon and RVV, and Phase~2 uses the resulting implementation as a fixed reference for subsequent optimization. Because the baseline and optimization candidates execute on the same hardware, their outputs can be compared directly during optimization search. 
\section{Overview of \sys}

\begin{figure*}[t]
  \centering
  \includegraphics[width=\textwidth]{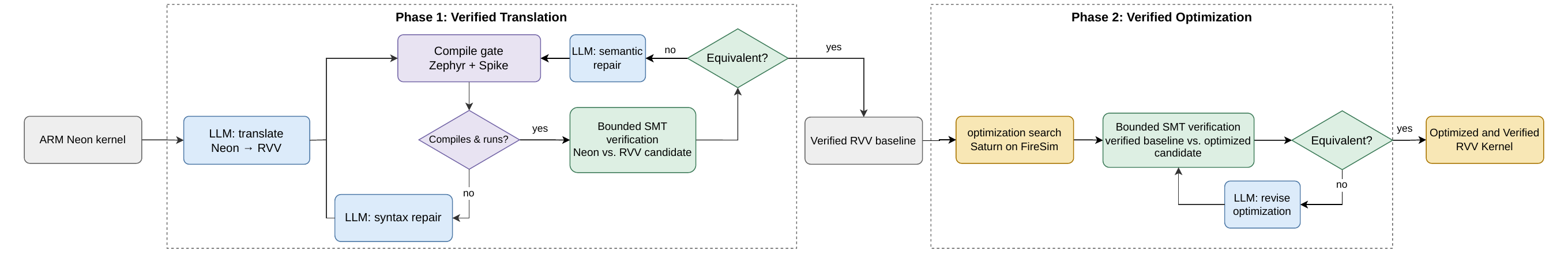}
  \caption{End-to-end \sys pipeline for Neon-to-RVV translation and optimization with integrated verification. In the translation phase, \sys generates a candidate RVV implementation with LLM guidance and checks equivalence using symbolic execution and SMT solving; in the optimization phase, it searches for faster RVV variants using correctness and performance feedback, re-verifying the selected candidate against the verified baseline.}
  \label{fig:overview}
  \vspace{-0.1in}
\end{figure*}

\sys translates Neon intrinsic kernels into RVV implementations, verifies them against the source, and then optimizes the verified translations for the target hardware. Fig.~\ref{fig:overview} summarizes this two-phase workflow. Consider the FP32 vector--scalar multiplication kernel in Fig.~\ref{fig:Neon-vmulc}: the Neon implementation processes four FP32 elements at a time and handles the remaining elements through a separate tail path. In Phase~1, the LLM rewrites this structure into the RVV implementation in Fig.~\ref{fig:rvv-vmulc}, where a single \texttt{vsetvl}-controlled loop selects the active vector length, performs the vector load and multiply, and advances the pointers by exactly the number of elements processed.

The generated RVV candidate then passes through the Phase~1 validation path. For example, compilation first checks that operations such as \texttt{\_\_riscv\_vsetvl\_e32m2} are well-formed, while concrete execution checks that the translated kernel produces the expected outputs on selected inputs. Candidates that survive these inexpensive checks are symbolically compared against the Neon implementation over bounded configurations. A successful check establishes the RVV translation as the verified Phase~1 baseline. Phase~2 starts from this verified implementation and searches for faster RVV variants using measured latency and concrete correctness feedback. For example, the optimizer may change LMUL, unroll or pipeline the \texttt{vsetvl}-controlled loop, or reschedule loads, multiplies, and stores to better utilize Saturn, while preserving the same vector--scalar multiplication semantics. The highest-performing candidates are finally symbolically re-verified against the Phase~1 baseline before the optimized implementation is accepted.

\section{Translation}

Phase~1 uses a Neon kernel as the semantic reference and produces a compilable and executable RVV intrinsic implementation. Rather than treating verification as a downstream step, \sys couples LLM-based translation with two validation gates. The first gate compiles and executes the generated candidate on concrete inputs, providing a low-cost way to quickly reject invalid code and obvious functional mismatches before invoking the more expensive symbolic verifier. Candidates that pass this filter proceed to bounded formal equivalence checking against the Neon kernel. Translation begins with the Neon source kernel and any associated parameter-structure definitions, such as min/max bounds that clamp the kernel's output to a specified range, which are supplied to the LLM together with a structured translation prompt.

The goal of Phase~1 is not to optimize the kernel for a particular RVV implementation, but to produce a semantically equivalent, vector-length-agnostic RVV implementation. This requires more than replacing individual Neon intrinsics: the translation may also restructure loops, insert \texttt{vsetvl} operations, and update pointer arithmetic and loop bounds to follow the active vector length.

The prompt is designed to guide the LLM toward semantics-preserving RVV implementations while allowing the target code to differ structurally from the Neon source. It combines architectural guidance, intrinsic semantics, and annotated translation examples, and highlights correctness-sensitive behaviors such as floating-point semantics, fused versus non-fused operations, rounding, narrowing and widening conversions, lane semantics, vector-length management, and RVV SEW/LMUL constraints. Because equivalent Neon and RVV implementations may require many-to-many mappings between intrinsic sequences, the LLM may decompose a Neon intrinsic into multiple RVV intrinsics, combine multiple source operations into a single RVV operation, or reorder independent operations, provided that the resulting kernel preserves the observable semantics of the Neon source.

Despite this internal flexibility, \sys requires the generated RVV function to preserve the Neon kernel's calling interface, including argument ordering and data types. This common interface allows the compilation, execution, and verification harnesses to reuse the same input, parameter, and output-buffer setup for both implementations.

\subsection{Compilation and Execution Checking}

Once the LLM generates a candidate RVV translation, \sys subjects it to two validation gates. The first is a low-cost compile-and-execute check: \sys builds the generated RVV candidate using the Zephyr RTOS toolchain~\cite{zephyr_chipyard_sw} and executes it with Spike~\cite{riscv_spike}, a RISC-V ISA functional simulator with RVV support. Compilation filters invalid generations, including nonexistent or mistyped intrinsics, type errors, and illegal SEW/LMUL combinations, where the selected element width is incompatible with the requested vector-register grouping. Execution then compares the candidate's outputs against a concrete reference implementation, catching functional mismatches that survive compilation. This comparison considers the resulting outputs, so the Neon and RVV implementations may load or process data in different orders as long as they produce the same observable output. Because this gate exercises only selected concrete inputs and parameter settings, passing it does not establish equivalence; instead, it provides a low-cost filter before bounded formal verification.

Failures trigger stage-specific repair. For a compilation failure, \sys returns the compiler diagnostic and current RVV candidate to the LLM. The LLM is then asked to produce a revised candidate that addresses the specific failure.  This generate → compile → repair loop continues until the candidate passes both checks or exhausts a bounded retry budget. A passing candidate proceeds to formal equivalence checking; otherwise, \sys reports that automated translation failed for the kernel and would need manual inspection.

\section{Verification}

After a candidate passes the compile-and-execute gate, \sys invokes its symbolic verification engine. The verifier replaces the native Neon and RVV headers and compiles both kernels against replacement intrinsic definitions that preserve their source-level C interfaces while constructing SMT terms instead of executing hardware instructions. This allows the original Neon source and generated RVV candidate to execute within the same generated verification harness. The same harness can be compiled against either cvc5\cite{b17} or Bitwuzla\cite{niemetz2020bitwuzlasmtcomp2020} without changing its kernel-specific logic. It invokes both implementations over the same symbolic inputs and compares the values written to separate symbolic output buffers under the configured equivalence policy. The intrinsic models, symbolic memory model, verification harness, and selected SMT solver together form \sys's trusted computing base; equivalence is therefore established relative to these modeled semantics.

\subsection{Modeling semantics symbolically}

We define the verification problem as bounded functional equivalence between the Neon source and RVV candidate for a fixed input configuration and target \texttt{VLEN}. Both kernels are evaluated over the same symbolic inputs and parameters, and the verifier checks whether any assignment can cause their observable outputs to differ. The equivalence property does not cover memory safety, pointer validity, cache behavior, performance, floating-point exception flags, or other architectural state.

The symbolic library is organized as a shared core and separate Neon and RVV intrinsic definitions. \sys models the vector values and memory accessed by the kernel: vector values are represented as collections of symbolic lane terms, while memory is represented as a byte-addressed array of symbolic values. Arithmetic and logical operations construct bit-vector or floating-point terms, lane operations rearrange symbolic values, and memory operations read from or write to symbolic buffers. The intrinsic definitions follow the operational semantics specified by the Arm Advanced SIMD intrinsic reference for Neon~\cite{b11} and the RVV intrinsic documentation and vector extension specification~\cite{b15, riscv_v_spec}.

\begin{figure}[t]
  \begin{minted}[
    fontsize=\scriptsize,
    baselinestretch=0.82,
    linenos,
    numbersep=3pt,
    xleftmargin=1.2em,
    breaklines,
    breakautoindent=false
  ]{cpp}
class RVVVector {
  std::vector<Term> elements_;
  size_t elem_bits_;
  TermManager* tm_;
public:
  RVVVector(TermManager& tm, size_t elem_bits,
            const std::vector<Term>& data)
    : elements_(data), elem_bits_(elem_bits),
      tm_(&tm) {}
  Term getElement(size_t i) const {
    return elements_[i];
  }
  size_t getVL() const {
    return elements_.size();
  }
};
  \end{minted}
  \vspace{-.1in}
  \caption{RVV symbolic vector representation. Each element
  of the runtime-sized container represents one active
  symbolic lane.}
  \label{fig:rvv-vector}
\end{figure}

\begin{figure}[t]
  \begin{minted}[
    fontsize=\scriptsize,
    baselinestretch=0.82,
    linenos,
    numbersep=3pt,
    xleftmargin=1.2em,
    breaklines,
    breakautoindent=false
  ]{cpp}
RVVVector __riscv_vfmul_vf_f32m2(
    RVVVector& v, float x, size_t vl) {
  auto& tm = g_ctx->tm;
  Term sx = mk_fp32_from_float(tm, x);
  std::vector<Term> r; r.reserve(vl);
  for (size_t i = 0; i < vl; ++i) {
    Term lane = rvv_load_as_fp32(tm, v.getElement(i));
    Term product = tm.mkTerm(Kind::FLOATINGPOINT_MULT,
        {g_ctx->fp.rounding_mode, lane, sx});
    r.push_back(rvv_store_fp32_as_bv(tm, product));
  }
  return RVVVector(tm, 32, r);
}
  \end{minted}
  \vspace{-.1in}
  \caption{Expanded symbolic model of the RVV
  vector--scalar multiplication used in
  Fig.~\ref{fig:rvv-vmulc}.}
  \label{fig:rvv-intrinsic-symbolic}
\end{figure}

Neon and RVV vectors use different symbolic representations that reflect their respective programming models. Neon types are represented as fixed-size collections of symbolic lanes parameterized by element width and lane count. RVV types instead use dynamically sized symbolic vectors, shown in Fig.~\ref{fig:rvv-vector}, where each element of the container represents one active symbolic lane. Both representations contain symbolic terms from the same underlying framework, allowing the ISA-specific models to operate over a common symbolic domain.

Fig.~\ref{fig:rvv-intrinsic-symbolic} illustrates how the active \texttt{vl} is used when modeling the \texttt{vfmul} operation from Fig.~\ref{fig:rvv-vmulc}. The intrinsic receives \texttt{vl} as an argument on line~2, and line~6 uses it to bound the computation to the active lanes. Line~4 converts the scalar operand into an FP32 term. For each lane, lines~7--10 convert the vector element into an FP32 term, construct an SMT floating-point multiplication under the configured rounding mode, and encode the result back into the vector's symbolic representation. Line~12 then constructs the result vector from these symbolic lane terms.

\subsection{Symbolic memory model}
\sys represents kernel memory using byte-addressed symbolic buffers. Each buffer is bound to a concrete base address, allowing pointer arithmetic performed by the original C kernel to be translated into byte offsets within the corresponding symbolic buffer. Typed loads assemble symbolic bytes into scalar or vector lane values, while stores decompose symbolic values back into bytes. 

Not all kernel memory accesses occur through SIMD intrinsics. For example, Fig.~\ref{fig:rvv-vmulc} performs a scalar load from \texttt{input\_b} on line~6, loads \texttt{input\_a} with an RVV vector intrinsic on lines~9--10, and stores \texttt{output} with an RVV vector intrinsic on line~13. While vector loads and stores are handled directly by the replacement intrinsic models, ordinary C expressions such as \texttt{*input\_b} would otherwise bypass them. During harness generation, \sys rewrites supported scalar dereferences, indexed reads, scalar moves, and parameter field accesses into helper operations that access the same byte-addressed symbolic memory model. This keeps values read through ordinary C code symbolic and incorporates them into the resulting SMT expressions.

\subsection{Verification harness}
\sys automatically generates a kernel-specific verification harness from the source function interface. A libclang-based frontend parses the kernel signature and identifies scalar bounds, input and output pointers, parameter structures, and indirect inputs. Using this information, the harness generator allocates and binds the required symbolic buffers, constructs the arguments for both the Neon and RVV executions, and determines the logical output region to compare. This automation allows the same verification infrastructure to support kernels with different interfaces without requiring a manually written equivalence harness for each translation.

For each verification configuration, the harness invokes the Neon and RVV implementations over the same symbolic inputs while maintaining separate output buffers. A configuration sets the input size or shape, target \texttt{VLEN}, and treatment of kernel-specific parameters. Parameters may either remain symbolic subject to valid bounds and constraints or be instantiated using curated edge-value configurations when fully symbolic reasoning is too expensive. The harness compares only the logical output region defined by the kernel interface. For non-contiguous outputs, it uses the corresponding strides to compare logical elements while ignoring padding or unrelated memory between them.

\subsection{Equivalence checking and repair}

The harness compares corresponding elements of the logical
output regions, requiring exact agreement for integer and
mask outputs and zero ULP tolerance for floating-point
outputs under IEEE-754 semantics (round-to-nearest-even,
no flush-to-zero, and distinct fused and unfused rounding).
The comparisons, which treat signed zeros and pairs of NaNs
as equivalent, are combined into a single condition
expressing output equivalence.

\sys then queries the solver to determine if there exists a symbolic input assignment that violates this condition. A satisfiable result produces a concrete counterexample identifying an input assignment and output location where the Neon and RVV implementations disagree. \sys returns this counterexample to the LLM together with the source kernel and current RVV candidate, and the repaired candidate re-enters the compilation and verification workflow. An unsatisfiable result establishes equivalence for all symbolic values within the configured verification domain.

Because verification is bounded by input size or shape, \sys repeats the equivalence query over progressively larger input sizes or selected multidimensional shapes until the configured verification budget is exhausted or a counterexample is found. Each completed query establishes equivalence within its fixed input size or shape, \texttt{VLEN}, parameter configuration, and input domain. If the verification budget is exhausted before the next configuration completes, \sys reports verification up to the largest completed bound. Although this does not establish equivalence for arbitrary unbounded problem sizes, each completed query covers all modeled input values at that configuration rather than a finite set of concrete test cases. This bounded scope is well matched to SIMD microkernels, whose larger inputs typically repeat the same vectorized computation: increasing the bound exercises additional vector iterations, pointer updates, and partial-vector or tail behavior. Moreover, if verification completes for the exact input size or shape and \texttt{VLEN} used in Phase~2, then equivalence is established for all modeled input values of that specific optimization workload. To our knowledge, \sys is the first Neon-to-RVV translation system to apply bounded symbolic equivalence checking directly over Neon and RVV intrinsic semantics. A candidate that satisfies the required verification configurations becomes the verified RVV baseline used by Phase~2.

\section{Optimization}

Phase~2 performs target-specific optimization of the verified RVV baseline produced by Phase~1. \sys implements a LLM-driven optimization framework for RVV kernels targeting the Saturn vector unit. The verified baseline serves as both the initial implementation for the search and the semantic reference against which optimized candidates are checked. Unlike Phase~1, Phase~2 uses measured target performance to guide generation toward faster implementations.

\begin{figure}[t]
  \centering
  \includegraphics[width=0.9\columnwidth,trim={0 4em 0 0}]{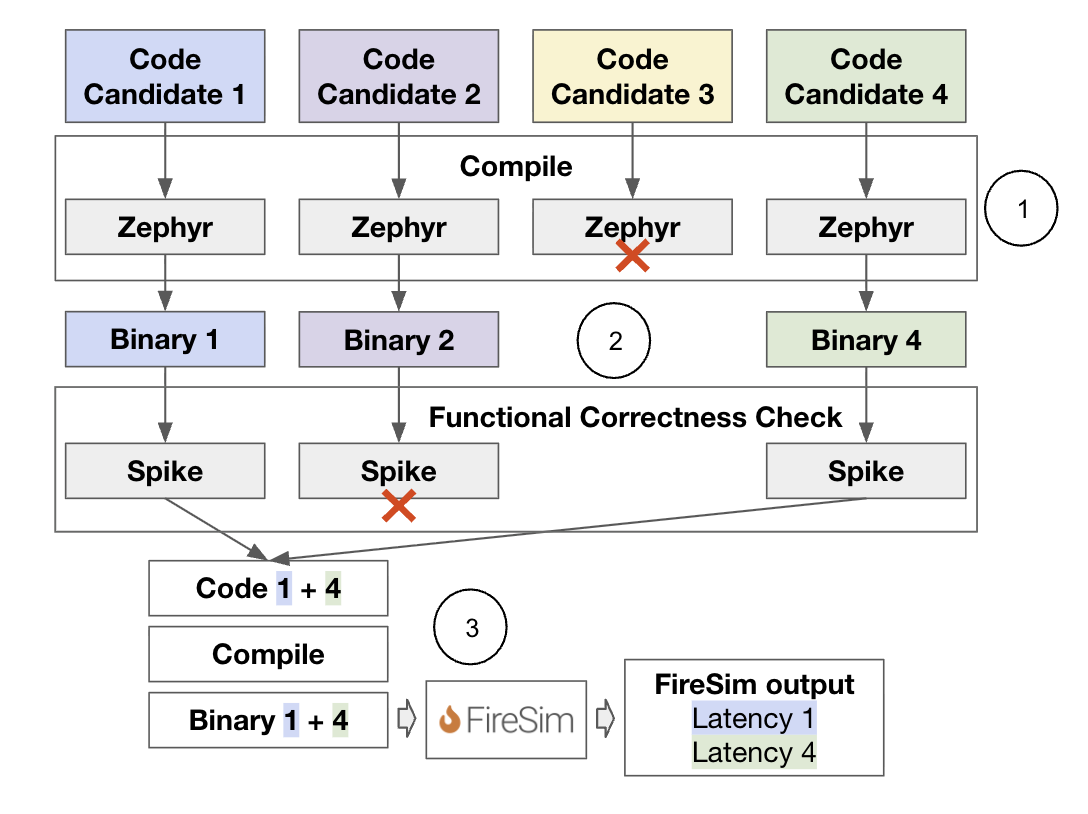}
  \caption{Optimization flow of Phase~2. Optimized RVV candidates are generated by the LLM-driven optimization search, compiled through Zephyr, filtered by correctness checks against the verified RVV baseline, and evaluated on the Saturn RVV backend through FireSim.}
  \label{fig:autocomp}
\end{figure}

Optimization creates a verification challenge: the search may produce many candidates whose loop structure, vector configuration, memory-access patterns, and instruction sequences differ substantially from the verified baseline, and applying symbolic equivalence checking to every candidate would make the search prohibitively expensive. \sys hence combines inexpensive compilation and concrete correctness checks with Saturn performance measurements during the search, reserving bounded symbolic equivalence checking for the final candidate or a small set of finalists. Shown in Fig.~\ref{fig:autocomp}, \sys iterates between LLM-guided candidate generation, correctness filtering, and Saturn performance measurement before applying bounded symbolic equivalence checking to the selected optimized implementation.

\subsection{Optimization Search}

\sys uses a plan-then-implement optimization process specialized for RVV kernels on Saturn. The optimization menu is organized at three levels: general kernel transformations, such as loop unrolling, restructuring, and software pipelining; RVV-specific transformations, such as LMUL tuning, \texttt{vsetvl} placement, register blocking, and memory-access selection; and microarchitecture-specific transformations derived from the Saturn documentation supplied to the LLM, such as scheduling to exploit vector chaining and the available issue and sequencer organization. Rather than directly rewriting the kernel, the LLM first proposes a targeted optimization plan and then generates an RVV implementation that applies the selected transformation. After candidates are compiled, checked, and measured, the retained implementations and their measured latencies are fed back into the next optimization iteration, and this process repeats for the configured search budget. This separation makes the search procedure itself reusable: targeting a different RVV microarchitecture would retain the general and RVV-specific transformations while replacing the Saturn-specific guidance and performance measurements with those of the new target.

These optimization steps are embedded in a bounded beam search initialized with the verified Phase~1 baseline. At each iteration, \sys generates multiple optimization plans and corresponding RVV implementations from the candidates retained in the beam. Candidates that pass the compilation and correctness checks described below are evaluated on Saturn and ranked by measured latency, with the best-performing candidates retained for the next iteration. Their latency measurements are included as feedback in subsequent planning prompts, allowing later optimization decisions to build on the measured effects of earlier transformations.

\subsection{Candidate Evaluation and Final Verification}

Each optimization iteration evaluates the generated candidates using the three-step flow shown in Fig.~\ref{fig:autocomp}. In Step~\circled{1}, \sys compiles each candidate using the Zephyr RTOS toolchain~\cite{zephyr_chipyard_sw}; candidates that fail to compile are discarded immediately. In Step~\circled{2}, successfully compiled candidates are executed on Spike, and their outputs are compared against those of the verified Phase~1 RVV baseline on representative concrete inputs and parameter settings. Candidates that produce incorrect outputs are also discarded, so only candidates that pass both checks proceed to target performance measurement.

In Step~\circled{3}, the remaining candidates are evaluated on Saturn through FireSim~\cite{firesim}, an FPGA-accelerated cycle-accurate simulation platform. The benchmarking harness measures execution latency in cycles, which provides the performance score used to rank candidates during beam search. The best-performing candidates are retained to seed the next optimization iteration, while the others are pruned. This compile--check--measure process repeats for the configured search budget, after which \sys selects a small set of the lowest-latency candidates for final symbolic verification.

Final symbolic verification occurs after the iterative search. \sys re-verifies the highest-performing candidates against the verified Phase~1 RVV baseline. This pairing is particularly natural for workload-specific optimization: candidates are optimized and measured for a fixed input size or shape, so the same target workload provides a bounded configuration for equivalence checking. Because the finalist queries are independent, they can be verified in parallel. The fastest candidate that passes bounded equivalence checking becomes the final verified implementation. A failed finalist is considered for counterexample-guided repair only if its measured performance could improve upon the current verified result and the repair remains within the configured budget. Repaired candidates re-enter the compile, concrete correctness, performance-measurement, and symbolic-verification flow. If no optimized candidate can be verified or repaired, \sys retains the verified Phase~1 baseline.
\section{Evaluation}

\subsection{Benchmark and Hardware Configuration}

Our evaluation uses microkernels from XNNPack~\cite{xnnpack}, a popular open source library of highly optimized neural-network inference kernels for CPUs. XNNPack provides implementations of operations including elementwise arithmetic, reductions, pooling, data conversion, convolution, depthwise convolution, GEMM, and related quantized kernels across multiple SIMD ISAs and data types.

We restrict the benchmark suite to kernels that have both a corresponding Neon implementation and a manually implemented RVV baseline, and are written using intrinsics rather than vector assembly. Applying these criteria yields 35 kernels, which we use throughout our translation, verification, and performance experiments.

The evaluated kernels are compact but have implementation diversity. The Neon references contain a median of 56 source lines, with more than $80\%$ below 150 LOC and the largest kernel reaching 493 LOC. The Neon implementations use 165 distinct intrinsics, while the combined Neon--RVV corpus uses roughly 300. The suite therefore spans both simple elementwise kernels and substantially more complex reduction, convolution, and GEMM-style implementations, exercising a broad range of translation and optimization behaviors.

We evaluate RVV kernels on Saturn~\cite{b12}, an open-source, parameterized RISC-V Vector Unit coupled with a Shuttle scalar core~\cite{shuttle_docs} integrated in Chipyard ~\cite{chipyard}. We use two Saturn configurations: \texttt{VLEN}=128/\texttt{DLEN}=64 and \texttt{VLEN}=512/\texttt{DLEN}=256 bits.  The 128-bit configuration provides a controlled comparison with Neon2RVV~\cite{neon2rvv}, which preserves Neon's fixed 128-bit execution granularity. The 512-bit configuration represents a higher-throughput RVV configuration~\cite{vlen}, representative of designs targeting data-parallel neural-network inference workloads such as those in XNNPack, and allows us to evaluate whether generated kernels can exploit the wider vector resources available on Saturn.

\subsection{Evaluation Methodology}

We measure kernel latency using FireSim's cycle-accurate simulation of Saturn and report execution cycles. For each kernel and Saturn configuration, all compared implementations use the same workload size, Shuttle core, Saturn issue organization, and memory hierarchy.

We compare \sys against four RVV baselines. Our primary reference is the RVV implementation provided by XNNPack, representing expert-written, target-specific code. As a compiler-generated baseline, we use GCC auto-vectorization on each kernel's corresponding scalar implementation provided by XNNPack, compiling for RISC-V target with RVV enabled. The remaining two baselines, Neon2RVV~\cite{neon2rvv}, a compiler that implements Neon intrinsics using RVV intrinsics, and SIMDe~\cite{b13}, a portable header library that implements Neon intrinsics on RVV, allow the original Neon kernel to execute on RVV while largely preserving its source structure. For \sys, we report performance for both the verified Phase~1 translation and the Phase~2 optimized implementation. Because not every baseline is available for every kernel, each comparison uses only the kernels supported by that baseline. For example, Neon2RVV and SIMDe each build successfully for 32 of the 35 kernels, so their results are collected on those 32 kernels.

For the LLM-driven stages, Phase~1 uses Gemini~3.1~Pro for translation and counterexample-guided repair. Symbolic verification progressively increases the bounded input size or shape under a 10-minute total verification budget per kernel. Phase~2 uses Gemini~3.1~Pro and Gemini~3.8~Flash within a bounded beam search with beam size \(B=4\); for each retained candidate, the optimizer generates \(N=4\) optimization plans and two implementations per plan, and runs for \(T=8\) iterations. Phase~2 finalists are symbolically re-verified against the Phase~1 RVV baseline at the workload size or shape used during optimization and the corresponding target \texttt{VLEN}.

\subsection{Translation and Verification}

We first evaluate whether \sys can translate the 35 XNNPack Neon kernels into RVV implementations that pass the Phase~1 validation and bounded equivalence checks. \sys successfully produces an RVV implementation for all 35 kernels that compiles and passes the concrete execution check. Each translated kernel also passes every bounded symbolic equivalence query that completes within the configured verification budget, establishing equivalence to the corresponding Neon source over the symbolic input domain of each completed configuration. Across the benchmark suite, Phase~1 takes an average of 13 minutes per kernel, including translation, compilation and concrete checking, and bounded symbolic verification. Phase~2 optimization and verification takes an average of 2 hours and 26 minutes per kernel.

Verification is performed over progressively larger input sizes or selected multidimensional shapes. For each completed configuration, the input values remain symbolic while the input size or shape and target \texttt{VLEN} are fixed. Small configurations exercise basic functional behavior, while larger configurations increase loop iteration counts and expose vector-length and tail-handling behavior. Simpler elementwise kernels typically verify at larger bounds, whereas convolution, GEMM, and other structurally complex kernels reach smaller bounds because their symbolic executions generate substantially larger solver queries. If the verification budget expires before the next configuration completes, \sys records the largest completed configuration as the largest successfully verified bound. Appendix
Tables~\ref{tab:bounds-vlen128} and~\ref{tab:bounds-vlen512}
detail the verified bounds, symbolic input domains, and
parameter constraints for each kernel at both target VLENs.

Generated RVV candidates typically compile within 1--2 LLM
attempts, while semantic mismatches generally require an
additional 1--3 counterexample-guided repair iterations.
Across our evaluation, 3 kernels in Phase 1 and 5
in Phase 2 produced candidates that passed concrete testing
but failed symbolic verification, with all identified
errors subsequently repaired. For example, an optimized
FP32-to-FP16 conversion kernel passed concrete tests that
sampled inputs from $[-1,1]$, but symbolic verification
revealed that removing NaN handling caused a NaN input
(\texttt{0xFFFFFFFF}) to produce negative infinity
(\texttt{0xFC00}). 

\subsection{XNNPack RVV vs.\ SALTyRN RVV}

We first compare the Phase~1 translations against the handwritten RVV implementations in XNNPack to assess how much performance is retained after correctness-oriented translation. The translated kernels achieve a geometric mean of \(0.95\times\) handwritten RVV performance at \texttt{VLEN}=128 and \(0.84\times\) at \texttt{VLEN}=512.

\begin{figure*}[t]
  \centering
  \includegraphics[width=\textwidth]{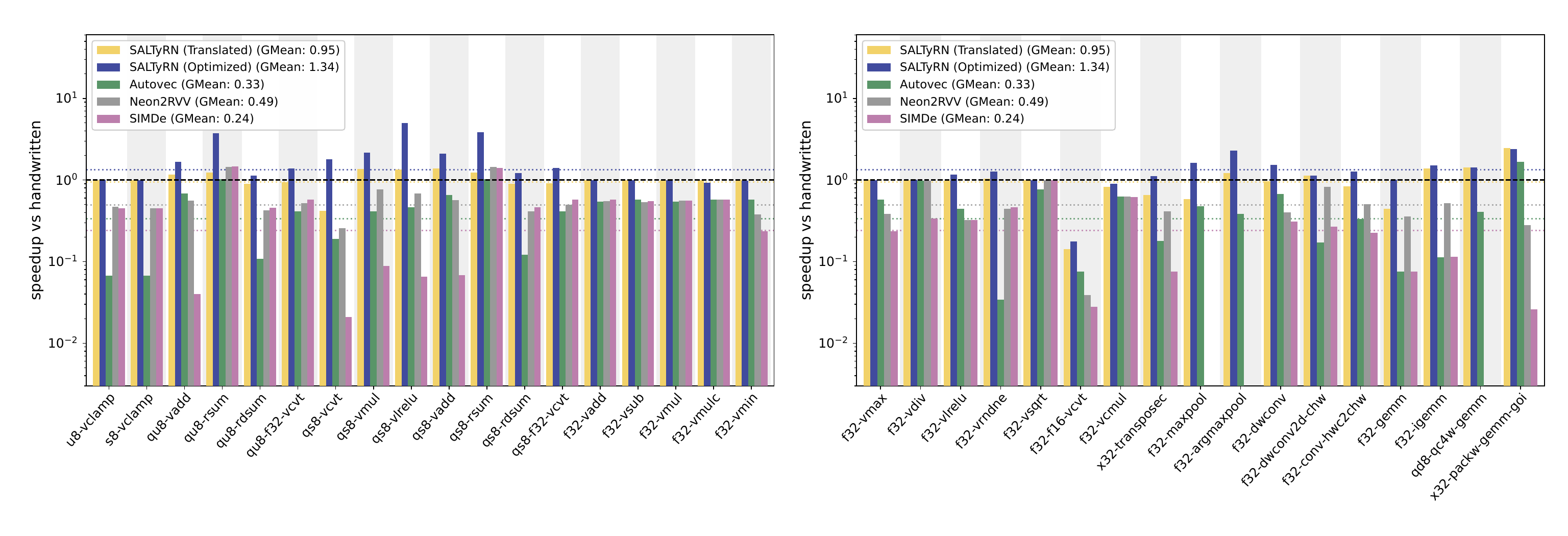}
  \vspace{-0.3in}
  \caption{Per-kernel speedup over the XNNPack RVV baseline for the
  \texttt{VLEN}=128 Saturn configuration
  (log scale; the dashed line marks \(1\times\) parity).
  Each per-kernel value is the geometric mean over the evaluated workload sizes.
  We report the Phase~1 translated kernel (Translated), the Phase~2 optimized
  kernel (Optimized), GCC auto-vectorization (Autovec), Neon2RVV, and SIMDe.
  Across the corresponding supported kernels, their geometric means relative to
  handwritten RVV are \(0.95\times\), \(1.34\times\), \(0.33\times\),
  \(0.49\times\), and \(0.24\times\), respectively.}
  \label{fig:rvv-speedup-128}
\end{figure*}

\begin{figure*}[t]
  \centering
  \includegraphics[width=\textwidth]{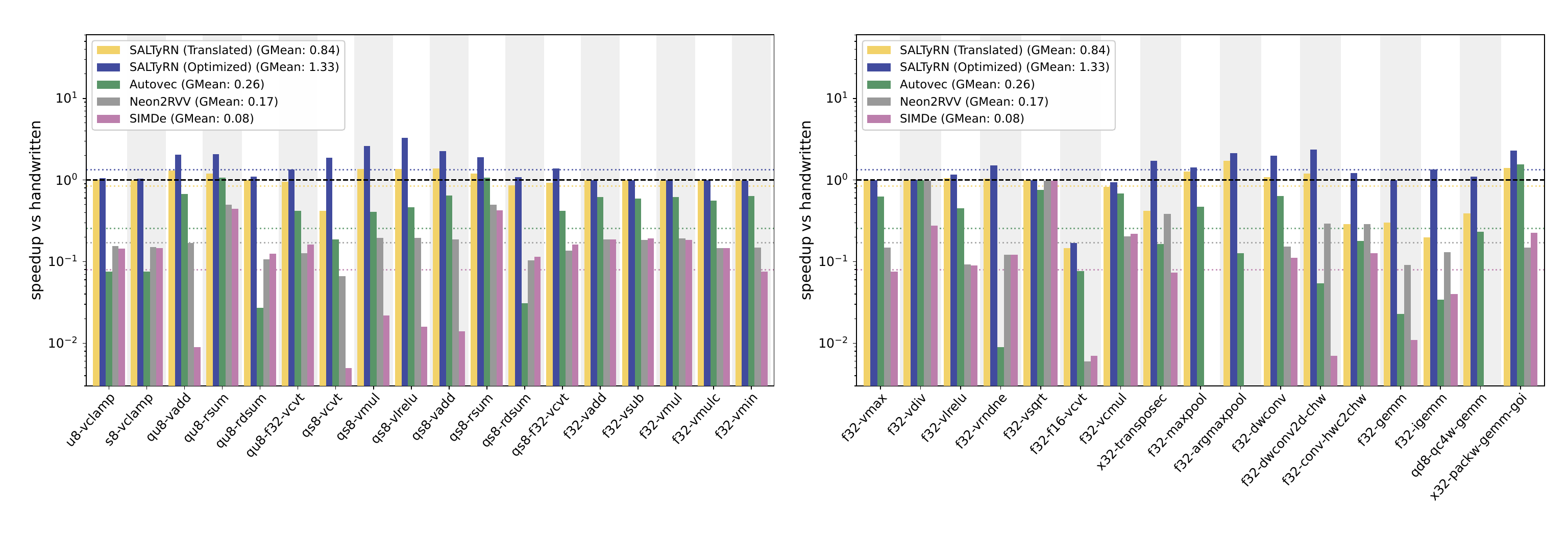}
  \vspace{-0.3in}
  \caption{Per-kernel speedup over the XNNPack RVV baseline for the
  \texttt{VLEN}=512 Saturn configuration (log scale; dashed line marks
  \(1\times\) parity). The geometric-mean speedups are
  \(0.84\times\) for Translated, \(1.33\times\) for Optimized,
  \(0.26\times\) for Autovec, \(0.17\times\) for Neon2RVV, and
  \(0.08\times\) for SIMDe.}
  \label{fig:rvv-speedup-512}
\end{figure*}

Figs.~\ref{fig:rvv-speedup-128} and~\ref{fig:rvv-speedup-512} report the per-kernel results. At \texttt{VLEN}=128, 14 of the 35 measured Phase~1 translations outperform XNNPACK RVV, 8 are at parity, and 13 are slower. At \texttt{VLEN}=512, 13 of the 35 translations outperform XNNPACK RVV, 11 are at parity, and 11 are slower.

For the kernels where generated RVV outperforms XNNPACK RVV kernels, the advantage comes from implementation choices that better match the Saturn backend and batch sizes. These include selecting a different LMUL, reducing loop overhead, performing some operations at a narrower vector grouping before widening, or using a tile shape that better fits the measured workload. The kernels that perform worse share a common pattern: the generated RVV code often preserves the structural choices of the Neon source too directly. This can lead to fixed-width or small-\texttt{vl} execution, conservative LMUL choices, and hard-coded tile sizes that do not scale with the target \texttt{VLEN}. In some cases, the generated code also misses RVV-specific features such as combining regularly structured memory accesses into fewer vector load or store instructions, scalar-operand vector forms, wider LMUL accumulation, or fused multiply-add operations. Because Phase~1 prioritizes semantic preservation rather than target-specific optimization, the LLM often retains structural choices from the Neon source. This can simplify the translation task but leave substantial performance on the table. The result is that simple elementwise kernels often translate into performant RVV implementations relative to XNNPACK implementations, while kernels that depend on RVV-specific data movement, tiling, widening, or reduction structure benefit more from target-aware optimization.

Overall, this supports the design choice of separating correctness from optimization. For complex kernels, preserving the semantics of the Neon source is already a difficult reasoning task: the model must account for loop structure, pointer movement, tail behavior, intermediate values, and architecture-specific intrinsic semantics. In this setting, it is natural for the model to keep the translated code close to the source Neon's structure, because this makes semantic preservation easier to maintain and verify. Expecting the same generation step to also discover hardware-specific performance strategies makes the task harder and increases the risk of subtle semantic errors. \sys therefore first establishes a verified RVV baseline, and then applies performance-focused transformations as a later stage where they can be checked against that baseline.

\subsection{Phase 2 Kernel Optimization}

\begin{figure}[t]
  \centering
  \includegraphics[width=0.90\columnwidth]{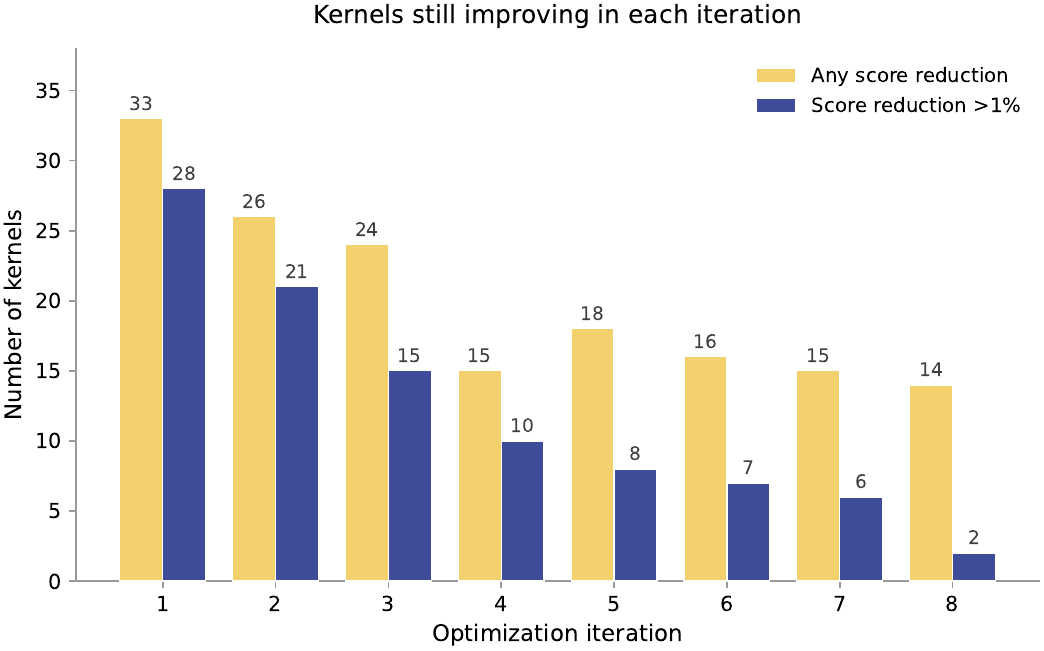}
  \caption{Number of kernels showing any latency improvement or more than 1\% improvement at each Phase~2 iteration for the \texttt{VLEN}=512 Saturn configuration.}
  
  \label{fig:kernels-still-improving}
\end{figure}

The previous results show that the generated RVV kernels are often competitive with handwritten RVV, but can lose performance on kernels that require more hardware-aware optimization. This is especially visible for complex kernels where a direct Neon-to-RVV translation preserves the source structure too closely, missing RVV-specific opportunities for improving vector utilization, memory access patterns, and loop structure. To evaluate whether these gaps can be reduced after correctness has already been established, we apply \sys's Phase~2 optimization to all 35 generated Phase~1 RVV kernels. In this phase, the verified RVV kernel from Phase~1 serves as the starting point, and the optimizer searches for faster variants using compilation results, correctness checks, and performance measurements from the Saturn backend.

We configure the search as a bounded beam search with beam size \(B=4\), meaning that each iteration keeps at most four promising candidate implementations. For each candidate in the beam, the optimizer generates \(N=4\) optimization plans. The search runs for \(T=8\) iterations, after which the best candidate that passes symbolic correctness checks is selected as the final \sys output and compared against the XNNPACK RVV and the other baselines. We choose \(T=8\) because the search exhibits strong diminishing returns by that point. As shown in Fig.~\ref{fig:kernels-still-improving}, the number of kernels achieving more than a 1\% latency improvement drops from 28 in the first iteration to only 2 by iteration 8, suggesting that additional iterations are unlikely to provide substantial gains.

As shown in Fig.~\ref{fig:rvv-speedup-512}, the optimization phase raises the suite’s geometric-mean performance relative to handwritten RVV from $0.84\times$ to $1.33\times$. For a few kernels whose Phase~1 translation is already at parity with handwritten RVV, such as \texttt{f32-vmulc} at \texttt{VLEN}=128 and \texttt{f32-vadd} at \texttt{VLEN}=512, the optimized kernel is slightly slower across the evaluated sizes.The largest gains occur when the initial generated implementation leaves substantial hardware-aware optimization opportunities, such as inefficient vector length choices, unnecessary loop overhead, or suboptimal instruction selection. In these cases, the optimizer can recover large speedups over the generated baseline. These results suggest that a verified generated RVV implementation can serve as a useful correctness-preserving starting point even when it is not initially performance optimal.

\subsection{Compiler Auto-Vectorization vs.\ SALTyRN RVV}

An alternative to translating existing SIMD code is to rely on compiler auto-vectorization. For the kernels with a corresponding scalar XNNPack implementation, we compile the scalar code with GCC targeting RVV at \texttt{-O3} and compare the resulting implementation against the Phase~1 translation and Phase~2 optimized output from \sys.

\sys substantially outperforms auto-vectorization under both Saturn configurations. At \texttt{VLEN}=128, the auto-vectorized kernels achieve a geometric mean of 0.33$\times$ the performance of handwritten RVV, compared with 0.95$\times$ for the Phase~1 translations and 1.34$\times$ after Phase~2 optimization. Thus, the translated and optimized kernels are approximately 2.8$\times$ and 4.0$\times$ faster than auto-vectorization, respectively. At \texttt{VLEN}=512, the corresponding geometric means are 0.26$\times$, 0.84$\times$, and 1.33$\times$, giving \sys speedups of 3.3$\times$ before optimization and 5.2$\times$ after optimization.

The performance gap comes from both missed vectorization and differences in the vector code produced when vectorization succeeds. Compiling the scalar baselines shows that several kernels, including rounding, row reductions, transpose, and boundary-heavy convolutions, emit no RVV instructions. Other kernels are vectorized but retain inefficient structure inherited from the scalar implementation. For example, byte-clamp kernels widen byte values to 32-bit lanes before applying min/max operations and then narrow them again, while the GEMM baseline vectorizes the original small scalar-derived tile rather than restructuring the computation around multiple vector accumulators. In contrast, \sys generates explicit RVV implementations that can directly express appropriate lane widths, vector memory operations, and register tiling.

\subsection{Neon2RVV and SIMDe vs.\ SALTyRN Kernels}

We compare \sys against two mechanical-porting baselines that execute the original Neon kernels on RVV: Neon2RVV~\cite{neon2rvv}, a compiler that implements Neon intrinsics using RVV intrinsics, and SIMDe~\cite{b13}, a portable header library that implements the intrinsics of one SIMD ISA on another, including Neon on RVV. Both preserve the source intrinsic semantics and largely retain the original Neon execution structure. This makes them useful for functional portability, but neither restructures the kernel to take advantage of RVV's vector-length-agnostic programming model. Unlike \sys, neither provides a formal equivalence-checking stage for translated kernels.

This distinction becomes clearer when comparing the two Saturn configurations. Across the 32 kernels supported by both baselines in both configurations, Neon2RVV achieves a geometric mean of \(0.49\times\) handwritten RVV performance at \texttt{VLEN}=128 and \(0.17\times\) at \texttt{VLEN}=512, and SIMDe achieves \(0.24\times\) and \(0.08\times\). Both show a larger performance gap relative to handwritten RVV on the wider configuration. SIMDe is slower than Neon2RVV on most kernels, outperforming it on only 8 of the 32 kernels at \texttt{VLEN}=128 and 7 at \texttt{VLEN}=512.

The main limitation is that preserving Neon intrinsic semantics also tends to preserve Neon's fixed-width work granularity. For example, an FP32 Neon operation processes four elements at a time, and both baselines preserve this four-element granularity even on a \texttt{VLEN}=512 machine, where an RVV operation with \texttt{LMUL}=1 can process up to 16 FP32 elements at once. The resulting performance gap is therefore not purely a consequence of lane parallelism: it also depends on memory access patterns, instruction throughput, dependencies, register grouping, and kernel structure. This is visible across several kernel families, including FP32-to-FP16 conversion, depthwise convolution that applies a separate spatial filter per channel, GEMM weight packing that rearranges weights into a layout optimized for matrix multiplication, and quantized elementwise operators that perform arithmetic on low-precision integer values. In these cases, exploiting wider vectors often requires changes to the kernel's vector organization rather than a direct intrinsic substitution.

\section{Related Work}

DSLs have seen increasing adoption as a means of exposing specialized capabilities and programming models while improving productivity and performance. A prominent example is Spark \cite{b8} for large-scale data processing, which provides high-level abstractions for distributed computation.

In terms of code translation, LLMLift \cite{b16} introduces an LLM-assisted framework for translating programs written in general-purpose programming languages into DSL, while enforcing semantic equivalence through formal verification. In LLMLift, an LLM is used to generate candidate DSL implementations, which are then lifted into an intermediate representation and checked for correctness using an SMT solver. This approach enables correctness-preserving translation across abstraction levels, particularly for tensor-oriented DSLs such as PyTorch. While conceptually related to \sys in its use of LLMs combined with formal reasoning, LLMLift targets high-level language translation and relies on an explicit intermediate representation, whereas our approach operates directly on low-level SIMD intrinsics and uses symbolic execution to reason about instruction-level semantics.

SIMD Everywhere (SIMDe)~\cite{b13} is an open-source portability framework designed to enable SIMD intrinsic code to run across a wide range of architectures without requiring application developers to manually rewrite each kernel for every target ISA. SIMDe provides implementations of SIMD intrinsics, such as ARM Neon and x86 SSE/AVX, by mapping them onto available target SIMD instructions when possible and falling back to portable scalar C otherwise. Developers can therefore continue writing against a familiar intrinsic API, but supporting a new backend still requires manually implementing and maintaining the corresponding target-specific mappings inside SIMDe. Recent SIMDe releases include RVV implementations for many Neon intrinsics, falling back to portable scalar C where no RVV mapping exists.

Neon2RVV~\cite{neon2rvv} extends this SIMDe-style header-mapping approach to RVV, implementing ARM Neon intrinsics on top of RVV intrinsics. Like SIMDe, however, it mechanically mirrors the source Neon intrinsic structure and provides no formal equivalence guarantee, so translated kernels retain Neon's fixed-width execution granularity rather than exploiting RVV's scalable vector model. We use both Neon2RVV and SIMDe as portability baselines in our evaluation.

\section{Conclusion}

We presented \sys, an end-to-end tool that combines LLM-guided translation, SMT-based bounded symbolic equivalence checking, and hardware-targeted optimization to migrate ARM Neon intrinsic kernels to RVV with bounded, machine-checked equivalence guarantees. Evaluation on publicly available kernels shows that \sys produces RVV implementations that outperform expert-written and compiler-generated baselines. By establishing correctness first and optimizing second, \sys substantially reduces the manual effort of cross-ISA SIMD kernel migration while maintaining a verified baseline as a semantic safety net throughout the process.

\clearpage
\appendix
\section{Artifact Appendix}

\subsection{Abstract}

The artifact contains the source code of \sys{} (the Phase~1 LLM-driven Neon-to-RVV translator, the symbolic verification engine with cvc5 and Bitwuzla backends, and the Phase~2 Saturn optimization framework), together with the Neon sources of the 35 XNNPack kernels and their Phase~1 translated and Phase~2 optimized RVV kernels. The provided scripts verify these kernels, measure their speedups on Saturn in FireSim on AWS F2, and run the full pipeline end to end on selected kernels.

\subsection{Artifact check-list (meta-information)}

{\small
\begin{itemize}
\item {\bf Compilation:} Zephyr SDK 1.0.0-beta1 (GCC 14.3.0) for RVV; \texttt{-O3} for scalar
auto-vectorization; Neon2RVV (\texttt{2abbe36}, included)
and SIMDe v0.8.4-rc3 for Neon baselines; GCC 13.3 or
Clang/LLVM 18.1 (C++17), with CMake 3.20--3.31, for
verification. All tools are public; setup installs the
RISC-V toolchain.
\item {\bf Model:} Gemini~3.1~Pro and Gemini~3.8~Flash, via API.
\item {\bf Run-time environment:} AWS EC2 FireSim manager (c5.4xlarge, Ubuntu 24.04); F2 instances for FPGA runs.
  
  \item {\bf Hardware:} AWS EC2 instances (c5.4xlarge, f2.6xlarge).
  
  \item {\bf Run-time state:} LLM outputs are nondeterministic; regenerated kernels may differ from the provided ones.
  \item {\bf Metrics:} Verification outcome and largest verified bound; execution latency in cycles; speedup over XNNPack RVV (geometric mean).
  \item {\bf Output:} Verified RVV kernels, verification bounds, cycle counts, and speedup against baselines.
  
\item {\bf Experiments:} Bounded verification of the provided kernels; end-to-end translation and optimization of four kernels; speedups over XNNPack RVV and baselines on FireSim.
  
  \item {\bf How much disk space required (approximately)?:} About 60\,GB (Chipyard with FireSim 29\,GB, Zephyr 14\,GB, verification build files up to 13\,GB); 100\,GB free recommended.

  \item {\bf How much time is needed to prepare workflow (approximately)?:} From scratch, about 3 hours 40 minutes: Chipyard with FireSim (30 minutes), Zephyr (30 minutes), Python environment and solvers (10 minutes), and building the two FPGA images (2.5 hours). However prebuilt image can be provided through AWS.
  
  \item {\bf How much time is needed to complete experiments (approximately)?:} On the provided kernels: re-verification takes about 2 hours per \texttt{VLEN} on 8 cores, and measuring speedups (all 35 kernels and baselines on FireSim) about 1 hour at \texttt{VLEN}=128 and 2.5 hours at \texttt{VLEN}=512. Re-running the pipeline: Phase~1 takes about 20 minutes per kernel and \texttt{VLEN}, and Phase~2 about 2.5 hours per kernel.
  
  \item {\bf Publicly available?:} Yes.
  \item {\bf Code licenses (if publicly available)?:} Multiple
  \item {\bf Archived (provide DOI)?:} 10.5281/zenodo.24299315
\end{itemize}
}

\subsection{Description}

\subsubsection{How to access}

The artifact is available at \url{https://github.com/keaganchern/SALTyRN-AE}. It needs about 2\,GB after cloning and about 60\,GB with the toolchain installed.

\subsubsection{Hardware dependencies}
\label{ae:hw}

One AWS EC2 c5.4xlarge instance (``manager'' instance; 8 physical cores, 32\,GB RAM) and one f2.6xlarge instance (``run farm'' instance) are required. We provide two pre-built FPGA images (Saturn at \texttt{VLEN}=128 and 512) to avoid the multi-hour FPGA build process. The images are available publicly through AWS.

\subsubsection{Software dependencies}
SALTyRN runs on Ubuntu 24.04 (x86-64). Chipyard (commit \texttt{a7946ed}, with FireSim and Spike) and the
Zephyr SDK are set up as described in the Installation section; \texttt{./ae.sh setup} installs everything
else, with the versions pinned in the repository README. Use ssh or mosh to access the FireSim manager
instance. Re-running translation or optimization requires a Gemini API key or Vertex AI access.

\subsection{Installation}
All experiments run on one FireSim manager instance on AWS, which launches F2 FPGA instances when needed. First, follow the FireSim documentation\footnote{\url{ https://docs.fires.im/en/latest/aws-ec2-f2-initial-setup/}} to create the manager instance (we used a c5.4xlarge with Ubuntu 24.04), completing the AWS EC2 F2 initial setup. You should then have a manager instance with an IP address and the \texttt{firesim} key; use ssh or mosh to log in. Then:

\begin{enumerate}
  \item \textbf{Clone SALTyRN}:
\begin{shellcmd}
$ git clone https://github.com/keaganchern/SALTyRN-AE.git ~/saltyrn
$ cd ~/saltyrn && git submodule update --init third_party/autocomp
\end{shellcmd}

  \item \textbf{Set up Chipyard and FireSim.} Clone Chipyard to \texttt{\textasciitilde/chipyard} (or set \texttt{CHIPYARD\_PATH}) and add the Saturn configurations used for SALTyRN:
\begin{shellcmd}
$ git clone https://github.com/ucb-bar/chipyard.git ~/chipyard
$ cd ~/chipyard && git checkout a7946ed
$ cp ~/saltyrn/ae/firesim/SaturnConfigs.scala \
     generators/firechip/chip/src/main/scala/
\end{shellcmd}
  Run the following, which will initialize dependencies and set up Chipyard and FireSim (see SALTyRN \texttt{README.md} for a note on Ubuntu 24.04 if there is issues with this step):
\begin{shellcmd}
$ ./build-setup.sh
$ cd sims/firesim && source sourceme-manager.sh
$ firesim managerinit --platform f2
\end{shellcmd}
  Note that \texttt{sourceme-manager.sh} must be sourced every time you log in to the instance.

  \item \textbf{Set up Zephyr}, the RISC-V toolchain used to compile kernels for Spike and FireSim (in a new shell):
\begin{shellcmd}
$ cd ~/saltyrn && git submodule update --init third_party/zephyr
$ cd third_party/zephyr
$ source scripts/install_conda.sh
$ bash scripts/install_submodules.sh
$ bash scripts/install_toolchain_sdk.sh
$ git submodule update --init third-party/XNNPACK
\end{shellcmd}

  \item \textbf{Install the remaining dependencies} with the setup script, and set the Gemini API key, which is needed only to re-run translation and optimization:
\begin{shellcmd}
$ cd ~/saltyrn && ./ae.sh setup
$ export GOOGLE_API_KEY=<key>
\end{shellcmd}
  
\end{enumerate}

\subsection{Experiment workflow}
\label{ae:workflow}
All commands run from \texttt{\textasciitilde/saltyrn} on the FireSim manager. Each writes its results to \nolinkurl{out/}.

\begin{enumerate}
  \item \textbf{Verification of the provided kernels:} Bounded symbolic equivalence checking of each provided Phase~1 kernel against its Neon source, and of each Phase~2 kernel against its Phase~1 kernel, with a 10-minute budget per kernel:
\begin{shellcmd}
$ ./ae.sh verify --vlen 128,512
\end{shellcmd}
  This writes \nolinkurl{out/bounds_vlen128.csv} and \nolinkurl{out/bounds_vlen512.csv}, with the largest verified Phase~1 and Phase~2 bound of each kernel.

  \item \textbf{Speedups of the provided kernels:} Measures the Phase~1 and Phase~2 kernels, GCC auto-vectorization, Neon2RVV, and SIMDe on Saturn, and computes their speedups over XNNPack's handwritten RVV kernels:
\begin{shellcmd}
$ ./ae.sh speedups --vlen 128,512
\end{shellcmd}
  This writes \nolinkurl{out/speedups_vlen128.csv} and \nolinkurl{out/speedups_vlen512.csv}, with each kernel's speedup per implementation and the geometric means.

  \item \textbf{End-to-end pipeline} (about 2.5 hours per kernel and \texttt{VLEN}): Runs Phase~1 translation with its compile, Spike, and verification checks; Phase~2 optimization with $B=4$, $N=4$, two implementations per plan, and $T=8$ iterations; and the final verification of the optimized kernel against its Phase~1 translation. We suggest three kernels at \texttt{VLEN}=512, and one at \texttt{VLEN}=128:
\begin{shellcmd}
$ ./ae.sh e2e f32-vadd --vlen 512
$ ./ae.sh e2e f32-f16-vcvt --vlen 512
$ ./ae.sh e2e f32-vrndne --vlen 512
$ ./ae.sh e2e f32-vadd --vlen 128
\end{shellcmd}
  Each run writes \nolinkurl{out/e2e-<kernel>-<vlen>/summary.json}. Other kernels can be translated alone with:
\begin{shellcmd}
$ ./ae.sh phase1 --kernels <kernels> --vlen 128,512
\end{shellcmd}
\end{enumerate}

\subsection{Evaluation and expected results}

The expected results are in \nolinkurl{artifact/expected/}: \nolinkurl{final_vlen<128/512>_bounds.csv} holds the bounds of Tables~\ref{tab:bounds-vlen128} and~\ref{tab:bounds-vlen512}, and \nolinkurl{final_vlen<128/512>_speedups.csv} the speedups plotted in Figs.~\ref{fig:rvv-speedup-128} and~\ref{fig:rvv-speedup-512}. The CSVs in \nolinkurl{out/} have the same columns, and \texttt{./ae.sh verify} and \texttt{./ae.sh speedups} print each result next to its expected value.

\begin{itemize}
  \item \textbf{Verification:} every provided Phase~1 kernel verifies against its Neon source, and every Phase~2 kernel against its Phase~1 kernel, with no counterexample. Since bounds depend on the CPU's single-core speed, those in \nolinkurl{out/bounds_vlen<128/512>.csv} match the expected ones within about 10\% (or one size step for multidimensional kernels with small bounds).
  \item \textbf{Speedups:} \nolinkurl{out/speedups_vlen<128/512>.csv} matches the expected speedups, with the geometric means within a few percent and individual kernels within 10\%. At \texttt{VLEN}=128, the geometric means are $0.95\times$ (Translated), $1.34\times$ (Optimized), $0.33\times$ (Autovec), $0.49\times$ (Neon2RVV), and $0.24\times$ (SIMDe); at \texttt{VLEN}=512, they are $0.84\times$, $1.33\times$, $0.26\times$, $0.17\times$, and $0.08\times$.
  \item \textbf{End-to-end:} for each of the four suggested kernel and \texttt{VLEN} pairs (Sec.~\ref{ae:workflow}), the pipeline produces a Phase~1 translation that compiles, passes the Spike check, and verifies against the Neon source, and a Phase~2 kernel that verifies against its Phase~1 translation.
\end{itemize}

Because LLM generation is nondeterministic, re-running Phases~1 and~2 may produce
different kernels and speedups.

\subsection{Methodology}

Submission, reviewing and badging methodology:

\begin{itemize}
  \item \url{https://www.acm.org/publications/policies/artifact-review-badging}
  \item \url{http://cTuning.org/ae/submission-20201122.html}
  \item \url{http://cTuning.org/ae/reviewing-20201122.html}
\end{itemize}

\clearpage

\bibliographystyle{ACM-Reference-Format}
\bibliography{references}

\clearpage
\onecolumn

\begin{center}
{\LARGE\bfseries Appendix\par}
\end{center}
\vspace{1em}

\setcounter{section}{0}

\section{Benchmark Suite}
\label{sec:benchmark-suite-appendix}

\begin{table}[H]
\centering
\caption{XNNPack microkernels used in the evaluation.}
\label{tab:benchmark-suite}
\fontsize{8.2}{9.2}\selectfont
\setlength{\tabcolsep}{5pt}
\renewcommand{\arraystretch}{1.03}

\begin{tabularx}{0.98\textwidth}{
  @{}>{\ttfamily}p{0.21\textwidth} X@{}
}
\toprule
\textbf{\rmfamily Kernel} & \textbf{Description} \\
\midrule

u8-vclamp & Clips each unsigned 8-bit value to a specified minimum and maximum. \\
s8-vclamp & Clips each signed 8-bit value to a specified minimum and maximum. \\
qu8-vadd & Adds two unsigned quantized arrays, correcting for their scales and zero points, then rounds and clamps the output. \\
qu8-rsum & Sums an unsigned 8-bit array and adds the result to an existing unsigned 32-bit accumulator. \\
qu8-rdsum & Sums unsigned 8-bit values across rows and adds the sums to existing unsigned 32-bit accumulators, one per channel. \\
qu8-f32-vcvt & Converts unsigned quantized values to 32-bit floats using $(x-\mathrm{zero\_point}) \times \mathrm{scale}$. \\
qs8-vmul & Multiplies two signed quantized arrays, correcting zero points and using float scaling to round and clamp back to int8. \\
qs8-vlrelu & Applies quantized leaky ReLU using different multipliers for values above and below the input zero point. \\
qs8-vcvt & Requantizes signed int8 values from one scale and zero point to another using fixed-point arithmetic and saturation. \\
qs8-vadd & Adds two signed quantized arrays, correcting for their scales and zero points, then rounds and clamps the output. \\
qs8-rsum & Sums a signed 8-bit array and adds the result to an existing signed 32-bit accumulator. \\
qs8-rdsum & Sums signed 8-bit values across rows and adds the sums to existing signed 32-bit accumulators, one per channel. \\
qs8-f32-vcvt & Converts signed quantized values to 32-bit floats using $(x-\mathrm{zero\_point}) \times \mathrm{scale}$. \\
f32-vadd & Adds two float arrays element by element: $a[i] + b[i]$. \\
f32-vsub & Subtracts two float arrays element by element: $a[i] - b[i]$. \\
f32-vmul & Multiplies two float arrays element by element. \\
f32-vmulc & Multiplies every float element by one scalar constant. \\
f32-vmin & Selects the smaller value from each corresponding pair in two float arrays. \\
f32-vmax & Selects the larger value from each corresponding pair in two float arrays. \\
f32-vdiv & Divides two float arrays element by element: $a[i] / b[i]$. \\
f32-vlrelu & Applies leaky ReLU by scaling negative values by a slope and passing positive values through. \\
f32-vrndne & Rounds each float to the nearest integer, with ties rounded to even; results remain floats. \\
f32-vsqrt & Computes the square root of each float element. \\
f32-f16-vcvt & Converts 32-bit floats to 16-bit floating-point representations. \\
f32-vcmul & Multiplies complex arrays stored in separate real and imaginary regions: real $= a_r b_r - a_i b_i$, imaginary $= a_r b_i + a_i b_r$. \\
x32-transposec & Transposes rows and columns of a rectangular block of 32-bit elements using input and output strides, preserving their bits. \\
f32-argmaxpool & Finds the maximum within each pooling window independently per channel and stores both the value and its index. \\
f32-maxpool & Finds the maximum within each pooling window independently per channel, then clamps the result. \\
f32-dwconv-minmax & Applies a three-tap convolution independently to each channel, with per-channel weights, bias, and output clamping. \\
f32-dwconv2d-chw & Applies a $3 \times 3$ depthwise convolution to a channel plane in CHW layout, with stride 1, zero padding, bias, and clamping. \\
f32-conv-hwc2chw & Applies a $3 \times 3$, stride-2 convolution to three-channel HWC input and writes CHW output, including bias and clamping. \\
f32-gemm-minmax & Performs dense matrix multiplication with packed weights, adds bias, and clamps the output. \\
f32-igemm-minmax & Performs matrix multiplication using pointers to input patches, supporting convolution with bias and clamping. \\
qd8-f32-qc4w-gemm & Multiplies dynamically quantized int8 inputs by packed 4-bit weights, applies input and per-channel scales plus bias, and produces clamped float output. \\
x32-packw-gemm-goi & Packs grouped 32-bit weights and optional biases into interleaved blocks of two output channels for efficient GEMM access. \\

\bottomrule
\end{tabularx}
\end{table}

\clearpage
\onecolumn

\section{Prompts}
\label{sec:prompts}

\subsection{Translation Prompt}
\label{sec:translation-prompt}

\begin{figure}[H]
\centering
\begin{minipage}{0.96\textwidth}
\begin{minted}{text}
Translate AArch64 NEON intrinsic code into semantically equivalent RVV 1.0 C using only intrinsics from <riscv_vector.h>.

Goal: Arm-correct mode. The RVV output must produce the exact same result bits as the NEON source for every input. Do not accept approximations or behavioral differences.

Target: Saturn -- RVV 1.0, ELEN=64, VLEN={target_vlen}.

Frozen AArch64 FP environment: RMode=RNE, FZ=0, FZ16=0, DN=0, AH=0. RVV defaults (frm=RNE, subnormals preserved) match this profile.

Requirements:

1. Function signature and naming: Keep the exact function signature and parameter order from the selected source variant. Rename only the function suffix from __neon... to __rvv....

2. RVV loop structure: Replace NEON fixed-width loops, manual-unroll loops, and separate scalar/vector tail paths with a single RVV VLA stripmine loop. Each iteration must call vsetvl/__riscv_vsetvl_* using the remaining element count, process exactly vl elements, advance all input/output pointers by vl, and decrement the remaining count by vl. Do not preserve NEON loop widths such as 8, 16, or 32 elements; RVV's dynamic vl handles both full chunks and tails.

3. LMUL for VLEN={target_vlen}: Pick the largest LMUL (up to 8) that keeps the widest element type in the kernel within LMUL=8. At smaller VLEN, prefer higher LMUL so each stripmine iteration still processes a useful number of elements: VLMAX = LMUL * VLEN / SEW. For example, at VLEN=128, a single-width f32 kernel should use e32m8 (VLMAX=32) rather than a smaller group. Keep the SEW/LMUL ratio constant across width stages (for example, e8m2 -> e16m4 -> e32m8). Correctness is VLEN-agnostic regardless of this choice; LMUL affects performance only.

4. Preserve exact operation semantics: Follow the attached translation rules for correctness-sensitive behavior, including fused versus non-fused FMA, rounding modes, NaN handling, conversions, and estimate instructions.

5. Use only legal RVV intrinsics: Use only explicit, non-overloaded RVV intrinsics provided by <riscv_vector.h>. Do not invent instructions or intrinsic names.

6. Output format: Return only C code. Do not include Markdown or explanations outside the code.

Parameter struct:
{parameter}

NEON Code:
{source_code}
\end{minted}
\end{minipage}
\caption{Phase~1 Neon-to-RVV translation prompt.}
\label{fig:translation-prompt}
\end{figure}

\subsection{Verification Repair Prompt}
\label{sec:verification-repair-prompt}

\begin{figure}[H]
\centering
\begin{minipage}{0.96\textwidth}
\begin{minted}{text}
The following RVV translation of a NEON kernel compiled, ran, and passed functional testing, but formal verification found a concrete counterexample where the NEON and RVV outputs differ.

Original NEON Code:

```
{source_code}
```

Failed RVV Code:

```
{target_code}
```

Verification Counterexample:

```
{error}
```

This is a semantic mismatch, not a syntax or runtime issue. The NEON source is the ground truth.

Task:

- Repair the RVV code so it matches the NEON semantics exactly.
- Use the counterexample to localize the first wrong operation, then make the smallest local fix.
- Do not "fit" only the shown input. The repaired RVV code must be correct for all inputs.

Constraints:

- Do not change the function signature.
- Do not rewrite the kernel or change the overall algorithm.
- Do not change unrelated code, params usage, buffer layout, or loop structure unless that is the semantic bug.
- Preserve RVV VLA / stripmine structure unless the counterexample shows that tail handling is wrong.
- Use only valid RVV 1.0 intrinsics from `<riscv_vector.h>`.

Focus on verification-only bug classes:

- Wrong rounding behavior: truncation vs rounding, wrong `vxrm`, wrong shift direction, wrong order of shift and narrow
- Signed/unsigned mistakes in widening, narrowing, saturation, clip, min/max, or comparisons
- Missing sign/zero extension before widening arithmetic
- Wrong accumulator width or wrong cast before multiply-accumulate
- Wrong scalar broadcast or scalar type
- Tail, mask, merge, or lane-order mistakes
- Wrong saturation bounds or narrowing intrinsic family

Use the counterexample as follows:

- Compare the failing output element with the corresponding NEON computation path.
- Trace backward to the earliest RVV operation that could produce the wrong value.
- Fix that operation, not the downstream symptom.

Return ONLY the corrected intrinsics C code.
\end{minted}
\end{minipage}
\caption{Counterexample-guided verification repair prompt.}
\label{fig:verification-repair-prompt}
\end{figure}

\subsection{Compilation Repair Prompt}
\label{sec:compilation-repair-prompt}

\begin{figure}[H]
\centering
\begin{minipage}{0.96\textwidth}
\begin{minted}{text}
The following RVV translation of a NEON kernel failed to compile. Fix the compilation errors with the smallest edit possible.

Failed RVV Code:

```c
{target_code}
```

Compilation Error:

```
{error}
```

Rules:

- Fix only the compilation error(s) above. Do not rewrite the kernel or change the algorithm.
- Do not change the function signature.
- Use only valid RVV 1.0 intrinsics from `<riscv_vector.h>`. Do not invent instructions.
- Do not fix runtime, numerical, or performance issues unless they directly cause the compilation error.
- Do not change loop structure or VLA handling unless required to compile.
- Common fixes: wrong intrinsic name/suffix, wrong LMUL type, missing `__riscv_` prefix, wrong argument count, missing casts or includes.
- Return ONLY the corrected intrinsics C code.
\end{minted}
\end{minipage}
\caption{Compilation repair prompt used when a generated RVV candidate fails to compile.}
\label{fig:compilation-repair-prompt}
\end{figure}

\subsection{Optimization Prompt}
\label{sec:optimization-prompt}

\begin{figure}[H]
\centering
\begin{minipage}{0.96\textwidth}
\begin{minted}{text}
You are an expert performance engineer generating high-performance RVV code for the target hardware.

Hardware architecture and optimization guidance:

{hardware_context}

RVV intrinsic reference:

{rvv_intrinsics_reference}

The current implementation is:

```c
{current_code}
```

Rewrite the current implementation according to the following optimization plan:

{optimization_plan}

Requirements:

1. The rewritten program must be semantically equivalent to the original program within the configured numerical policy.
2. Keep the same function name and signature. Helper functions may be renamed or removed.
3. Tuple types used for segmented loads/stores must satisfy EMUL * NFIELDS <= 8.
4. Do not read or rely on tail or masked-off elements when using agnostic policies.
5. Do not assume or manually set vstart > 0.
6. Fault-only-first load intrinsics must receive a valid new_vl pointer.
7. Do not rely on the value of vxsat after fixed-point intrinsics.
8. Use standard C assignment to copy whole vector values rather than whole-register move intrinsics.
9. Return only the optimized code.

Optimized code:
\end{minted}
\end{minipage}
\caption{Phase~2 optimization prompt.}
\label{fig:optimization-prompt}
\end{figure}

\subsection{Optimization Menu}
\label{sec:optimization-menu}

\begin{figure}[H]
\centering
\begin{minipage}{0.96\textwidth}
\begin{minted}{text}
optimizations:
- strategy: reduce data movement
- strategy: overlap data movement and compute
- strategy: cache reused data in local memory instead of reloading from main memory
- strategy: loop tiling
- strategy: loop reordering and restructuring
- strategy: loop unrolling
- strategy: fuse operations
- strategy: use lower precision
- strategy: double buffering
- strategy: software pipelining
- strategy: hoist redundant operations out of loops
- strategy: eliminate redundant computation
- strategy: simplify or remove unnecessary code
- strategy: rewrite the algorithm to reduce total work
- strategy: Avoid using the `v0` register for non-mask operations to prevent unnecessary data movement
- strategy: Hoist or batch scalar stores away from vector compute regions so pending scalar stores do not block younger vector memory operations
- strategy: Prefer tail-agnostic and mask-agnostic policies over undisturbed modes to avoid reading destination registers
- strategy: Prefer explicit copies or initialization plus tail-agnostic operations over tail-undisturbed policies when preserving the destination is not required
- strategy: Prefer VL predication over masking when restricting computation to leading elements
- strategy: Maximize LMUL (register grouping) to reduce dynamic instruction count and increase chime length, avoiding register
    spills
- strategy: Keep `vsetvl` outside inner loops and group operations with the same SEW/LMUL to minimize configuration bubbles
- strategy: Use register blocking to keep the working set in vector registers and reduce reload traffic
- strategy: Match instruction ordering to Saturn issue topology; interleave integer and floating-point vector ops for Shared configs, but prioritize dependency reduction for Split configs
- strategy: Choose segmented load/store NF so NF x ELEN matches DLEN when possible to maximize Saturn segment-buffer throughput
- strategy: Distribute vector register destinations across VRF banks to reduce write-port conflicts between load and arithmetic results
- strategy: Use multiple accumulators to hide FMA latency and sustain issue throughput
- strategy: Use low LMUL for `vrgather.vv` to avoid quadratic costs, splitting high-LMUL shuffles into LMUL=1 shuffles
- strategy: Fold immediate scalar values into vector operations using `.vi`, `.vx`, or `.vf` intrinsic variants to reduce
    register pressure
- strategy: Prefer scalar-operand RVV forms such as `.vx`, `.vf`, or `vfmacc_vf` when one operand is broadcast across lanes
- strategy: Use `vmv.v.x` or `vmv.v.i` intrinsics to splat values, and `vmerge.vxm` for masked splats
- strategy: Use `vmv.v.i` with an immediate 0 to efficiently zero a vector register
- strategy: Use whole-register load/store and move intrinsics (`vmv1r.v` through `vmv8r.v`) for unpredicated VLEN-sized data movement without extra `vsetvl` setup
- strategy: Prefer unit-stride memory operations over strided or indexed operations, which are limited to one element per
    cycle
- strategy: Use unit-stride segment loads and stores for Array-of-Structures (AOS) to Structure-of-Arrays (SOA) conversions
- strategy: Interleave integer, floating-point, and memory vector intrinsics to maximize functional unit chaining and parallel
    issue
- strategy: Schedule scalar bookkeeping and address calculation instructions to overlap with vector instruction execution
- strategy: Avoid vector instructions that write to scalar registers in inner loops to prevent scalar pipeline stalls
- strategy: Vectorize reductions using element-wise vector operations in the loop body, deferring the final reduction to the
    tail code
- strategy: Use fault-only-first loads (`vle*ff`) for data-dependent loop termination instead of per-element bounds or sentinel checks
- strategy: Use widening FMA instructions such as `vfwmacc` or `vwmacc` for mixed-precision accumulation when they match the kernel math
- strategy: Use `vnclip` or `vnclipu` for saturating narrowing downcasts that would otherwise require separate shift, clamp, and narrow steps
- strategy: Avoid division or sqrt in inner loops; use strength reduction or move the expensive scalar work out of the vectorized hot path
- strategy: Minimize FRM or rounding-mode changes; set the rounding mode once outside hot loops when possible
- strategy: Round up VL to the data path width and issue a single `vsetvli` for operations without side effects on mixed-length
    vectors
- strategy: Use `vmerge` or `vfmerge` intrinsics to replace unpredictable data-dependent branches
- strategy: Use `vcompress.vm` for stream compaction and branch elimination when mask-selected elements need to be packed contiguously
- strategy: Use fractional LMUL for mixed-width loops to reduce register pressure and avoid spill code
- strategy: Use immediate AVL configurations for small known dimensions to avoid stripmining overhead
- strategy: Prefer vector slide instructions over arbitrary register gathers for regular access patterns; on Saturn, slides advance at DLEN bits per cycle while gathers and compress are element-wise
\end{minted}
\end{minipage}
\caption{Optimization menu supplied during Phase~2.}
\label{fig:optimization-menu}
\end{figure}

\clearpage
\onecolumn

\section{Bounded Verification Configurations}
\label{sec:verification-configurations}

Each kernel is symbolically verified under a 10-minute per-kernel
verification budget. Tables~\ref{tab:bounds-vlen128} and~\ref{tab:bounds-vlen512}
report the largest bound reached within this budget at \texttt{VLEN}=128 and 512,
for Phase~1 (translated RVV vs.\ Neon) and Phase~2 (optimized vs.\ Phase~1 RVV).
For one-dimensional kernels, the reported value is the largest number of
elements completed by the progressive bound sweep. For multidimensional
kernels, we report the ranges of each dimension that were verified.

\begin{table}[H]
\centering
\caption{Largest verified bounds at \texttt{VLEN}=128 within the 10-minute per-kernel verification budget. Phase~1 checks the translated RVV kernel against its Neon source; Phase~2 checks the optimized kernel against its Phase~1 baseline. A numeric bound is the largest element count verified; for multidimensional kernels, the listed dimensions are verified over the given ranges.}
\label{tab:bounds-vlen128}
\scriptsize
\setlength{\tabcolsep}{3pt}
\renewcommand{\arraystretch}{1.05}
\begin{tabularx}{\textwidth}{@{}>{\ttfamily}l >{\raggedright\arraybackslash}p{0.15\textwidth} >{\raggedright\arraybackslash}p{0.15\textwidth} >{\raggedright\arraybackslash}p{0.2\textwidth} >{\raggedright\arraybackslash}X@{}}
\toprule
\textbf{\rmfamily Kernel} & \textbf{Phase~1 bound} & \textbf{Phase~2 bound} & \textbf{Input domain} & \textbf{Parameters} \\
\midrule
f32-vadd & 907 & 913 & $2\times$ f32, all bit patterns & none \\
f32-vsub & 901 & 912 & $2\times$ f32, all bit patterns & none \\
f32-vmul & 903 & 913 & $2\times$ f32, all bit patterns & none \\
f32-vdiv & 903 & 917 & $2\times$ f32, all bit patterns & none \\
f32-vmax & 182 & 246 & $2\times$ f32, all bit patterns & none \\
f32-vmin & 183 & 246 & $2\times$ f32, all bit patterns & none \\
f32-vmulc & 923 & 924 & f32 array + f32 scalar, all bit patterns & none \\
f32-vsqrt & 919 & 930 & f32, all bit patterns & none \\
f32-vcmul & 422 & 404 & $4\times$ f32 (re/im of a and b), all bit patterns & none \\
f32-vrndne & 615 & 645 & f32, all bit patterns & none \\
f32-f16-vcvt & 488 & 522 & f32, all bit patterns & none \\
f32-vlrelu & 866 & 899 & f32, all bit patterns & slope: any f32 \\
qs8-rsum & 2910 & 3012 & int8, full range & none \\
qu8-rsum & 2822 & 2992 & uint8, full range & none \\
u8-vclamp & 2822 & 2883 & uint8, full range & min, max in [0, 255]; min $\le$ max \\
s8-vclamp & 2821 & 2884 & int8, full range & min, max in [$-$128, 127]; min $\le$ max \\
qu8-vadd-minmax & 418 & 306 & $2\times$ uint8, full range & zero points in [0, 255]; multipliers in [1, $2^{21}$]; shift in [12, 30]; output min $\le$ max in [0, 255] \\
qs8-vadd-minmax & 430 & 149 & $2\times$ int8, full range & zero points in [$-$128, 127]; multipliers in [1, $2^{21}$]; shift in [12, 30]; output min $\le$ max in [$-$128, 127] \\
qs8-vcvt & 933 & 562 & int8, full range & zero points in [$-$128, 127]; multiplier in [1, 65535] \\
qs8-vlrelu & 834 & 442 & int8, full range & zero points in [$-$128, 127]; positive multiplier in [1, 32768]; negative multiplier in [$-$32767, 32768] \\
qs8-vmul-minmax-fp32 & 583 & 429 & $2\times$ int8, full range & zero points in [$-$128, 127]; scale in [$2^{-16}$, $2^{8}$); output min $\le$ max in [$-$128, 127] \\
qu8-f32-vcvt & 708 & 712 & uint8, full range & zero point in [0, 255]; scale: any f32 \\
qs8-f32-vcvt & 666 & 717 & int8, full range & zero point in [$-$128, 127]; scale: any f32 \\
f32-argmaxpool & every pixel count; pooling elements, channels 1--7 & every pixel count; pooling elements, channels 1--4 & f32 inputs, all bit patterns & none \\
f32-dwconv-minmax & channels 1--124; every output width & channels, output width 1--17 & f32 inputs and weights, all bit patterns & clamp min $\le$ max, neither NaN \\
f32-dwconv2d-chw & input height, input width 1--13 & input height, input width 1--15 & f32 inputs and weights, all bit patterns & clamp min $\le$ max, neither NaN \\
f32-gemm-minmax & mr 1--4; nc, kc 1--18 & mr 1--4; nc, kc 1--20 & f32 inputs, weights and bias, all bit patterns & clamp min $\le$ max, neither NaN \\
f32-igemm-minmax & mr 1; nc, kc, ks 1--4 & mr 1; nc, kc, ks 1--7 & f32 inputs, weights and bias, all bit patterns & clamp min $\le$ max, neither NaN \\
f32-maxpool & every pixel count; kernel elements 1--41; every channel count & pixel count, kernel elements, channels 1--10 & f32 inputs, all bit patterns & clamp min $\le$ max, neither NaN \\
qd8-f32-qc4w-gemm-minmax & mr 1; nc, kc 1--16 & mr 1; nc, kc 1--18 & int8 activations and packed int4 weights, full range; weight scale positive finite; bias all bit patterns & clamp min $\le$ max, neither NaN; zero point in [$-$128, 127]; inv\_scale positive finite \\
qs8-rdsum & rows, channels 1--68 & rows, channels 1--71 & int8, full range & none \\
qu8-rdsum & rows, channels 1--65 & rows, channels 1--63 & uint8, full range & none \\
x32-packw-gemm-goi & every g; nc, kc 1--30 & g, nc, kc 1--13 & 32-bit weights and bias, all bit patterns & none \\
x32-transposec & block width, block height 1--61 & block width, block height 1--64 & 32-bit elements, all bit patterns & none \\
f32-conv-hwc2chw & input height, input width, output channels 1--6 & input height, input width, output channels 1--7 & f32 inputs and weights, all bit patterns & clamp min $\le$ max, neither NaN \\
\bottomrule
\end{tabularx}
\end{table}

\begin{table}[H]
\centering
\caption{Largest verified bounds at \texttt{VLEN}=512 within the 10-minute per-kernel verification budget. Phase~1 checks the translated RVV kernel against its Neon source; Phase~2 checks the optimized kernel against its Phase~1 baseline. A numeric bound is the largest element count verified; for multidimensional kernels, the listed dimensions are verified over the given ranges.}
\label{tab:bounds-vlen512}
\scriptsize
\setlength{\tabcolsep}{3pt}
\renewcommand{\arraystretch}{1.05}
\begin{tabularx}{\textwidth}{@{}>{\ttfamily}l >{\raggedright\arraybackslash}p{0.15\textwidth} >{\raggedright\arraybackslash}p{0.15\textwidth} >{\raggedright\arraybackslash}p{0.2\textwidth} >{\raggedright\arraybackslash}X@{}}
\toprule
\textbf{\rmfamily Kernel} & \textbf{Phase~1 bound} & \textbf{Phase~2 bound} & \textbf{Input domain} & \textbf{Parameters} \\
\midrule
f32-vadd & 907 & 894 & $2\times$ f32, all bit patterns & none \\
f32-vsub & 888 & 894 & $2\times$ f32, all bit patterns & none \\
f32-vmul & 906 & 892 & $2\times$ f32, all bit patterns & none \\
f32-vdiv & 906 & 894 & $2\times$ f32, all bit patterns & none \\
f32-vmax & 183 & 903 & $2\times$ f32, all bit patterns & none \\
f32-vmin & 183 & 900 & $2\times$ f32, all bit patterns & none \\
f32-vmulc & 920 & 907 & f32 array + f32 scalar, all bit patterns & none \\
f32-vsqrt & 922 & 910 & f32, all bit patterns & none \\
f32-vcmul & 417 & 392 & $4\times$ f32 (re/im of a and b), all bit patterns & none \\
f32-vrndne & 614 & 681 & f32, all bit patterns & none \\
f32-f16-vcvt & 485 & 519 & f32, all bit patterns & none \\
f32-vlrelu & 884 & 879 & f32, all bit patterns & slope: any f32 \\
qs8-rsum & 2754 & 2830 & int8, full range & none \\
qu8-rsum & 2691 & 2297 & uint8, full range & none \\
u8-vclamp & 2834 & 2834 & uint8, full range & min, max in [0, 255]; min $\le$ max \\
s8-vclamp & 2839 & 2839 & int8, full range & min, max in [$-$128, 127]; min $\le$ max \\
qu8-vadd-minmax & 427 & 302 & $2\times$ uint8, full range & zero points in [0, 255]; multipliers in [1, $2^{21}$]; shift in [12, 30]; output min $\le$ max in [0, 255] \\
qs8-vadd-minmax & 427 & 176 & $2\times$ int8, full range & zero points in [$-$128, 127]; multipliers in [1, $2^{21}$]; shift in [12, 30]; output min $\le$ max in [$-$128, 127] \\
qs8-vcvt & 935 & 527 & int8, full range & zero points in [$-$128, 127]; multiplier in [1, 65535] \\
qs8-vlrelu & 832 & 732 & int8, full range & zero points in [$-$128, 127]; positive multiplier in [1, 32768]; negative multiplier in [$-$32767, 32768] \\
qs8-vmul-minmax-fp32 & 582 & 181 & $2\times$ int8, full range & zero points in [$-$128, 127]; scale in [$2^{-16}$, $2^{8}$); output min $\le$ max in [$-$128, 127] \\
qu8-f32-vcvt & 705 & 712 & uint8, full range & zero point in [0, 255]; scale: any f32 \\
qs8-f32-vcvt & 710 & 715 & int8, full range & zero point in [$-$128, 127]; scale: any f32 \\
f32-argmaxpool & every pixel count; pooling elements, channels 1--7 & every pixel count; pooling elements, channels 1--4 & f32 inputs, all bit patterns & none \\
f32-dwconv-minmax & every channel count and output width & channels, output width 1--17 & f32 inputs and weights, all bit patterns & clamp min $\le$ max, neither NaN \\
f32-dwconv2d-chw & input height, input width 1--7 & input height, width 1--8 & f32 inputs and weights, all bit patterns & clamp min $\le$ max, neither NaN \\
f32-gemm-minmax & mr 1--4; nc, kc 1--5 & mr 1--4; nc, kc 1--7 & f32 inputs, weights and bias, all bit patterns & clamp min $\le$ max, neither NaN \\
f32-igemm-minmax & mr 1; nc, kc, ks 1--5 & mr 1; nc, kc, ks 1--6 & f32 inputs, weights and bias, all bit patterns & clamp min $\le$ max, neither NaN \\
f32-maxpool & every pixel count; kernel elements 1--38; every channel count & every pixel count; kernel elements, channels 1--7 & f32 inputs, all bit patterns & clamp min $\le$ max, neither NaN \\
qd8-f32-qc4w-gemm-minmax & mr 1; nc, kc 1--17 & mr 1; nc, kc 1--12 & int8 activations and packed int4 weights, full range; weight scale positive finite; bias all bit patterns & clamp min $\le$ max, neither NaN; zero point in [$-$128, 127]; inv\_scale positive finite \\
qs8-rdsum & rows, channels 1--67 & rows, channels 1--70 & int8, full range & none \\
qu8-rdsum & rows, channels 1--66 & rows, channels 1--14 & uint8, full range & none \\
x32-packw-gemm-goi & every g; nc, kc 1--31 & every g; nc, kc 1--30 & 32-bit weights and bias, all bit patterns & none \\
x32-transposec & block width, block height 1--63 & block width, height 1--63 & 32-bit elements, all bit patterns & none \\
f32-conv-hwc2chw & input height, input width, output channels 1--6 & input height, width, output channels 1--6 & f32 inputs and weights, all bit patterns & clamp min $\le$ max, neither NaN \\
\bottomrule
\end{tabularx}
\end{table}

\end{document}